# Open Industrial IoT Datasets for Smart Manufacturing Systems

M. Carmen Lucas-Estañ[1], Javier Gozálvez[1], Eloy González-Amor[1], Jorge Gómez-Jerez[1], Fernando Ubis[2]

[1]*Networked Systems Lab, I3E, Universidad Miguel Hernandez de Elche, Elche (Alicante), Spain*

[2]*Visual Components, Espoo, Finland*

*{m.lucas, j.gozalvez}@umh.es, Fernando.Ubis@visualcomponents.com*

***Abstract—*** **The Industrial Internet of Things (IIoT) is transforming manufacturing by interconnecting machines, sensors, mobile robots, controllers, and computing platforms into connected smart manufacturing environments. These environments generate large volumes of data that enable data-driven optimization of industrial processes, communication networks, and production systems. However, the development and benchmarking of such solutions remain constrained by the scarcity of openly available industrial datasets that realistically capture both manufacturing processes and IIoT communications. Existing datasets mainly address individual machines or production stages. To fill this gap, this paper presents six open datasets that jointly capture IIoT message generation across an entire smart manufacturing plant with time-aligned spatial and operational context. They record characteristics and generation times of the messages produced by IIoT devices together with the spatial positions, operational states, and production activities of all manufacturing assets, including machinery, sensors, programmable controllers, and automated guided vehicles (AGVs), over 24-hour production cycles. They are openly released for scenarios with varying numbers of AGVs, including AGV malfunctions or failures that affect industrial operations. The datasets are released together with the digital model and the message-generation and logging extensions, enabling the scenarios to be reproduced and modified. The analysis demonstrates that the datasets accurately reproduce representative IIoT communication patterns while enabling the identification of causal relationships between production events, equipment behavior, and data generation. The openly released datasets constitute a valuable resource for the research community and can support the design and evaluation of data-driven management and optimization solutions for Industrial IoT and smart manufacturing systems.**

## 1. Introduction

Factories are evolving into smart manufacturing environments in which machines, sensors, programmable controllers, mobile robots, and computing platforms are interconnected within data-intensive Industrial Internet of Things (IIoT) ecosystems. By integrating physical manufacturing assets with communication and computing infrastructures, IIoT technologies enable continuous data exchange and coordinated operation across the entire production system. The resulting data can support autonomous, data-driven management solutions aimed at improving the efficiency, reliability, resilience, and adaptability of manufacturing processes and their underlying communication and computing infrastructures [1]. These solutions include Artificial Intelligence (AI) and Machine Learning (ML) techniques that use operational and communication data to monitor industrial assets, detect anomalies, predict failures, and dynamically optimize production processes and resource allocation. The development, training, benchmarking, and validation of such solutions require comprehensive datasets that realistically represent both manufacturing operations and the communications among IIoT devices. However, access to suitable datasets remains a major limitation [2], particularly because industrial data may disclose sensitive information about production processes, equipment configurations, operational performance, or communication infrastructures. This scarcity of openly available data significantly hinders research and reproducibility, especially in smart manufacturing environments, where communication traffic, device interactions, asset mobility, and production activities are strongly interdependent and difficult to reproduce or model analytically.

Several manufacturing datasets have been released for applications such as product design, quality control, process monitoring, and fault analysis, as documented in [3]. However, most of them focus on individual machines, specific production stages, or a limited set of physical parameters, including vibration, electrical current, acceleration, and energy consumption [4]-[6]. For example, the dataset presented in [7] contains acceleration measurements collected from three Computer Numerical Control (CNC) milling machines over a two-year period of real-world production. It is accompanied by an extensive description of normal and abnormal operating conditions, making it suitable for process monitoring and anomaly detection. More recently, [8] presents a time-aligned multisensor dataset combining sound, acceleration, electrical current, and MTConnect controller data collected from CNC milling machines in both laboratory and real industrial production environments under normal and anomalous operating conditions. The datasets introduced in [9] and [10] broaden this perspective by considering complete production lines. The dataset in [9] includes pressure, temperature, and acceleration measurements collected along a production line and is particularly suitable for contextual fault analysis. Similarly, [10] presents two datasets obtained from sensors deployed throughout a manufacturing assembly line in a future-factory laboratory. These sensors capture data under both normal operating conditions and anomalous situations caused by missing components. From an industrial communications perspective, [11] characterizes real PROFINET traffic captured from multiple automotive plants during short, planned network-validation windows under normal and degraded operating conditions. The dataset supports network-performance assessment, maintenance, cybersecurity, and fault detection, but the underlying industrial data are not openly available because of confidentiality restrictions.

Despite the growing number and scope of manufacturing datasets, openly available datasets providing an integrated representation of both manufacturing operations and IIoT communications across an entire factory remain scarce. Existing datasets typically characterize individual machines, particular physical variables, or isolated stages of the production process. Consequently, they do not provide a holistic view of how communication traffic is generated throughout a manufacturing system or how this traffic relates to the locations, operational states, interactions, and production activities of the industrial assets involved. To the best of the authors’ knowledge, none of the existing publicly available datasets jointly provides a plant-wide record of the messages generated by IIoT devices and the contextual information needed to determine when and where those messages are generated, which devices generate them, and what the corresponding assets are doing at that time. This integrated information is essential for examining how IIoT message-generation patterns evolve in response to variations in production workflows and disruptive events, such as equipment errors, failures, or malfunctions. Its availability can support the development of resilient and predictive plant-management solutions, as well as the design and optimization of the communication networks, data infrastructures, and computing resources underpinning smart manufacturing systems.

This work addresses this gap by presenting six open IIoT datasets for smart manufacturing systems [12]. Their key novelty lies in the plant-wide and time-aligned integration of IIoT message-generation records with detailed contextual information about all industrial assets, including their identities, spatial positions, operational states, and production activities. The datasets were generated using a detailed digital model of an industrial plant implemented in the Visual Components factory simulation platform [13]. The digital model, which is also openly released in [12], reproduces the production processes, material flows, machine interactions, and IIoT data exchanges occurring over complete 24-hour production cycles.

Multiple datasets are provided for scenarios with different numbers of Automated Guided Vehicles (AGVs) transporting materials within the factory. The considered scenarios include both normal operating conditions and disruptive situations involving AGV malfunctions or failures that propagate through the production system and affect its operations and IIoT traffic generation. By linking communication events with the spatial and operational context of the assets that generate them, the datasets enable the analysis of causal relationships between production activities, equipment behavior, asset mobility, and IIoT communication patterns. The released datasets and digital model therefore constitute a valuable resource for developing, training, benchmarking, and evaluating data-driven and AI/ML-based solutions for IIoT traffic modeling, anomaly detection, predictive maintenance, industrial network management, and the joint optimization of manufacturing, communication, data, and computing resources.

The main contributions of this paper are as follows:

- Six open IIoT datasets covering complete 24-hour production cycles of a simulated steel-sheet stamping plant for automobile door manufacturing with 2, 3, and 5 AGVs, under both normal operating conditions and disruptive situations involving AGV malfunctions.
- A time-aligned representation that jointly records IIoT message-generation events, component positions, operational-state transitions, and AGV malfunction and repair events across the entire modeled plant.
- An openly released Visual Component digital model of the manufacturing plant, together with reusable message-generation and logging extensions that enable the scenarios to be reproduced, modified configurations to be simulated, and new datasets to be generated.
- An analysis of the generated datasets showing how production stages and disruptions affect message-generation patterns, together with the derivation of statistical models of selected inter-message intervals under normal and malfunction conditions.

The remainder of this paper is organized as follows. Section 2 describes the smart manufacturing plant scenario. Section 3 presents the IIoT data exchanges represented in the plant, and Section 4 defines the characteristics and communication requirements of the generated messages. Section 5 explains the message-generation and logging mechanisms. Section 6 describes the released datasets. Section 7 analyzes traffic generation under normal and malfunction conditions, while Section 8 derives statistical models for selected message sources. Section 9 discusses the applications and usability of the datasets, and Section 10 concludes the paper.

# 2. Smart Manufacturing Plant Scenario

The implemented digital model represents a highly automated steel-sheet stamping plant for automobile door manufacturing. The plant constitutes a representative smart manufacturing environment in which machines, sensors, robotic systems, mobile assets, industrial controllers, and monitoring platforms interact throughout the production process. It comprises three main areas: a storage warehouse for raw steel sheets, a production area containing three parallel press lines, and a shipping warehouse for finished products. AGVs transport raw steel sheets from the storage warehouse to the press lines. After processing, the manufactured sheets undergo automated quality inspection. Defective products are removed from the production flow, whereas accepted products are packed into boxes by human operators and subsequently transported by forklift to the shipping warehouse. The plant also incorporates a centralized monitoring system that periodically collects operational data from the devices and control systems distributed across the facility. Fig. 1 presents an overview of the plant and illustrates its principal areas, an AGV transporting material, and one of the press lines with its associated quality control system.

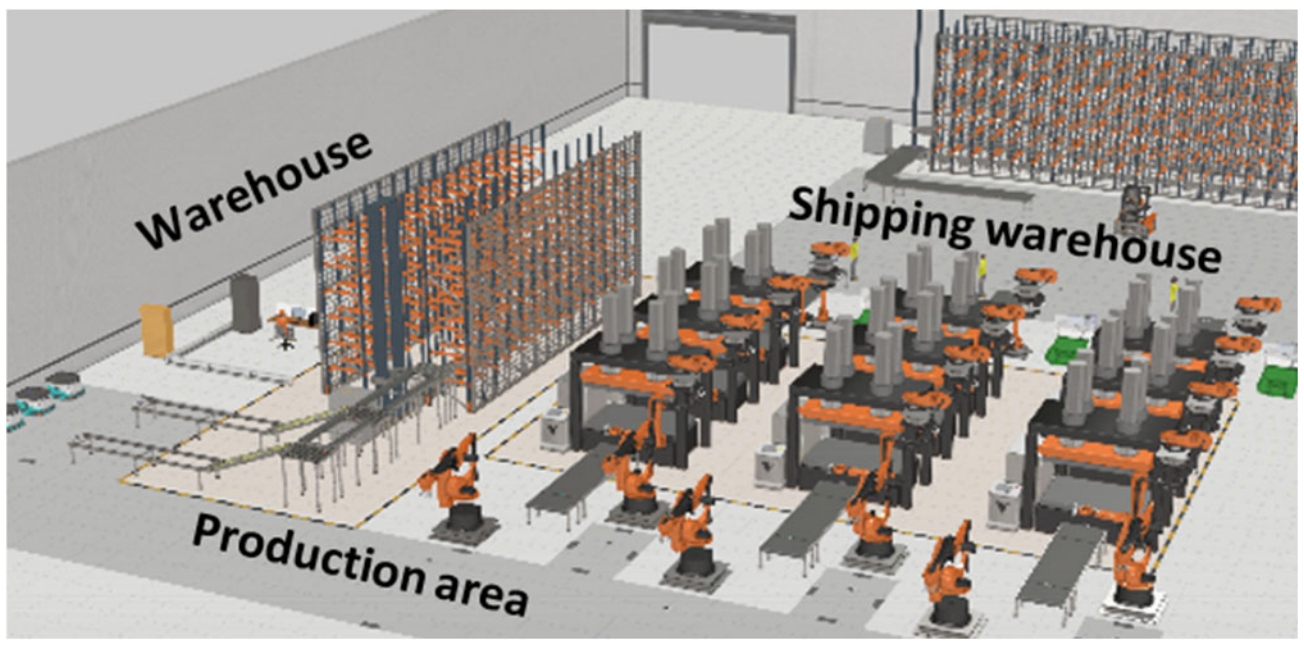

a) Plant overview.

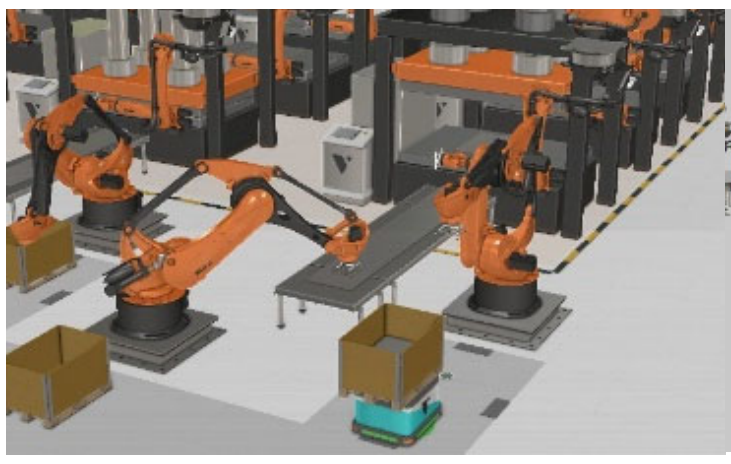

b) AGV transporting material.

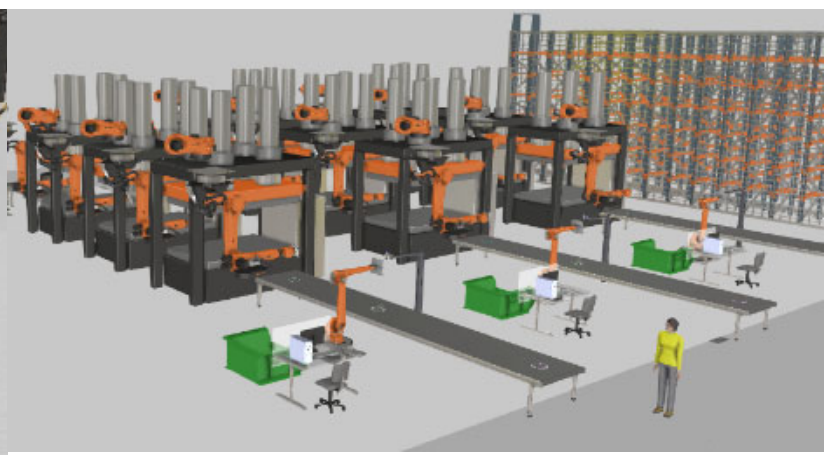

c) Press line and quality control.

Fig. 1. Industrial production plant.

The plant was modeled using Visual Components 4.10 (VC 4.10) [13]. The scenario was derived from a layout available in the VC 4.10 catalog that represents a real production line comprising three sequential presses for automobile door manufacturing. The original layout was extended with two additional parallel production lines, automated quality inspection systems, storage and shipping warehouses, AGV-based material transport, distributed sensing and control components, and a plant-wide monitoring system. These extensions result in a full-scale digital representation of the manufacturing plant and its associated IIoT ecosystem. The extended plant model is publicly available in [12].

## 2.1 Scenario description

The storage warehouse holds raw steel sheets before production. It comprises two racks, each measuring 13 × 6.4 m and containing 84 storage cells. Every cell is equipped with a presence sensor that generates a message whenever the cell changes from occupied to empty or from empty to occupied. These sensing events are reported to the Warehouse Management System (WMS), a software platform responsible for monitoring the inventory and coordinating warehouse operations. When a production line requests additional material, the WMS instructs a crane to retrieve the required steel sheets from their storage cell. The retrieved sheets are placed on a conveyor that transfers them to an AGV pickup area. The plant operates with $N$ AGVs, whose movements and material-transport tasks are coordinated by an AGV controller.

The production area consists of three identical press lines, each comprising three sequential presses. Every line includes two material-delivery stations at which AGVs unload steel sheets. Two robotic arms, one assigned to each delivery station, place the sheets onto a conveyor feeding the first press. Additional robotic arms located between consecutive presses transfer the partially processed sheets from one press to the next. The coordinated operation of the AGVs, conveyors, presses, and robotic arms is managed through their corresponding industrial controllers.

After the final pressing stage, a robotic arm places each processed sheet onto a conveyor leading to the quality inspection area. A high-resolution camera captures images of the sheet, which are analyzed in real time to identify manufacturing defects. If a defect is detected, a robotic arm removes the corresponding sheet from the production flow. Accepted sheets continue along the conveyor to the end of the line, where human operators place them into boxes. Once a box is full, it is transported by a human-operated forklift to the shipping warehouse.

The shipping warehouse contains two racks with a total capacity of 240 boxes of finished products and is managed by a second WMS. As in the storage warehouse, each storage cell is equipped with a presence sensor that generates a message whenever its occupancy state changes. These messages allow the WMS to maintain an up-to-date representation of the warehouse inventory and identify the cells available for incoming boxes. The forklift places each box onto a conveyor, which transports it to the crane loading area. The WMS then instructs the crane to transfer the box to an available storage cell.

Finally, the plant incorporates a Centralized Monitoring System (CMS) that periodically collects status and operational information from the main control and management components, including the two WMSs, the AGV controller, the press and robot controllers, and the quality control system. The CMS aggregates information generated across the different stages of the manufacturing process, providing plant-wide operational visibility. The collected data support real-time monitoring and can be used for historical analysis and data-driven decision-making. Together, the sensors, controllers, mobile assets, management systems, and CMS form the IIoT infrastructure represented in the digital plant model.

TABLE I. Smart Manufacturing Plant Parameter Configuration

| Variable | Values |
| --- | --- |
| Plant dimensions | 42 m x 56.11 m x 8 m |
| Storage warehouse shelves | 168 (6 tiers * 14 bays) |
| Shipping warehouse shelves | 84 (6 tiers * 14 bays) |
| AGVs velocity | 1.5 m/s |
| AGV path length | 19.3 – 44.1 m |
| Conveyor velocity | 0.2 m/s |
| Press operating times | 1 s (extension), 3 s (holding), 2 s (retraction) |
| Defective sheet rate | 5% |

## 2.2 Digital modelling of the smart manufacturing scenario

The digital model of the smart manufacturing plant was implemented using VC 4.10 [13], a 3D simulation platform for modeling industrial layouts, production workflows, and manufacturing processes. The platform provides functionalities for factory layout design, industrial component modeling, robot programming, and process simulation. It also allows the properties, behaviors, and operational capabilities of individual components to be configured, thereby enabling detailed representation of industrial assets and their interactions. VC 4.10 employs a discrete-event simulation approach in which manufacturing operations are represented as a chronological sequence of events. An event may initiate a machine operation, material movement, control action, or human task, which may in turn generate subsequent events and modify the state of one or more simulated components.

Physical and logical entities in the plant, including robots, conveyors, AGVs, sensors, and Programmable Logic Controllers (PLCs), are represented as software components whose characteristics and functionality are defined through properties and behaviors following an object-oriented modeling approach. Properties describe the characteristics and configurable parameters of a component and may remain static or change dynamically during the simulation. Behaviors implement its operational logic, state transitions, and interactions with other components. For example, the transport logic of an AGV is implemented through a script-based behavior, referred to as a *ResourceScript*, that manages the execution of transport tasks and the movement of the AGV within the plant. Python script behaviors allow custom methods to be implemented for representing the component-specific operational and control logic. By default, these scripts can include event-driven methods such as *OnStart()*, *OnRun()*, and *OnSignal()*. The *OnStart()* method is invoked at the beginning of the simulation and is primarily used to initialize the component and its variables. The *OnRun()* method implements its main runtime logic, whereas *OnSignal()* is invoked when the value of a connected signal changes. Signals provide an event-driven mechanism for coordinating components within the digital model. A script behavior must be connected to the relevant signal to access its value and respond to its changes through the *OnSignal()* method. These signals are extensively used to represent interactions and dependencies among manufacturing assets and control components. For example, in the AGV-based material transport process, task allocation is managed by an AGV controller whose main script monitors signals associated with other plant components. Changes in these signals represent operational events, such as a production line requesting additional material, and trigger the corresponding AGV transport tasks.

Another functionality used to define the manufacturing workflows is the Process Flow tool. This tool supports the modeling of production entities according to the Product–Process–Resource (PPR) model [14], which distinguishes among products, the processes performed on them, and the resources required to execute those processes. A Process Flow defines the sequence of processes through which a product passes and the transport operations connecting consecutive processes. In this context, a product is any entity that undergoes a sequence of operations within the plant, while a process is a task or action performed on that product.

The Process Flow Editor allows users to define process sequences and assign the resources responsible for transporting products between them, including robots, conveyors, or human operators. Fig. *2* .a illustrates an example Process Flow for a steel sheet, covering its movement from its arrival at the delivery area of a press line until it is loaded into the first press. Blue dots represent the individual processes, whereas green arrows represent the transport links between consecutive processes. The symbol displayed above each green arrow identifies the resource responsible for transporting the product between the corresponding processes. Fig. *2*.b shows the Product Flow Editor, in which the process sequence and the transport resources assigned to each transition are specified. In the example shown in Fig. *2*, the steel sheet is first transferred from the delivery area to the beginning of the conveyor by the first robotic arm. The conveyor then transports the sheet to its endpoint, after which a second robotic arm loads it into the first press.

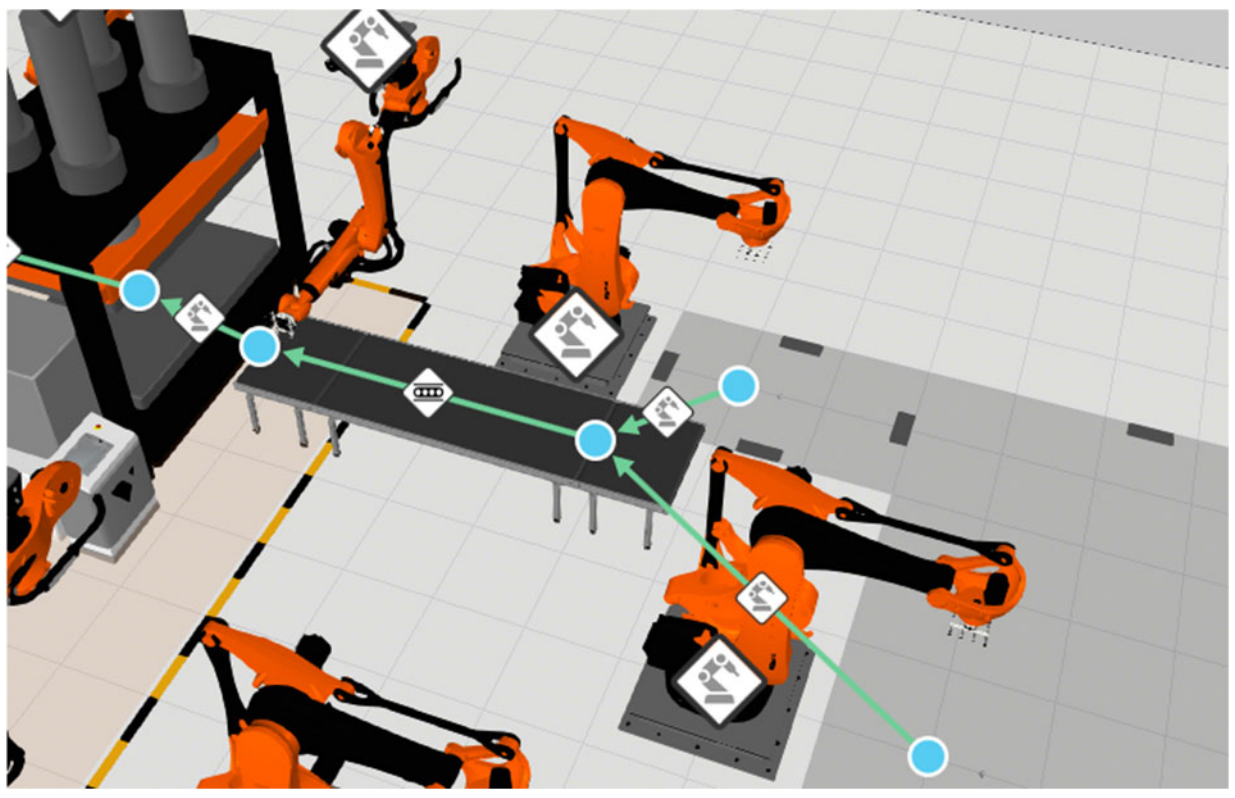

a) Proccess Flow.

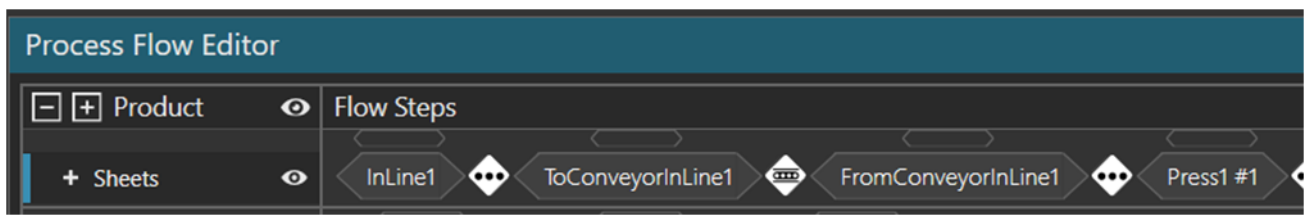

b) Product Flow Editor.

Fig. 2. Process Flow and Process Flow Editor.

## 2.3 Modeling of AGV malfunctions

This section describes how AGV malfunctions are modeled in the smart manufacturing scenario. Equipment malfunctions alter manufacturing workflows, asset availability, and the interactions among IIoT devices and control systems. Consequently, they can also modify the volume and temporal patterns of the communication traffic generated within the plant. Characterizing these effects is important for developing resilient IIoT solutions and ensuring that the underlying industrial communication and computing infrastructures can accommodate changes in operating conditions. Although malfunctions may affect any plant component, this work focuses on AGVs because they transport materials between the storage warehouse and all three production lines. Their unavailability can therefore propagate through the manufacturing process and affect several plant areas simultaneously.

An AGV malfunction may be caused by a failure in one of its components or subsystems, including its control software, attachments, traction system, drive unit, laser navigation system, or safety system [15]. Assuming a constant failure rate, the time to failure is modeled using an exponential distribution with rate parameter $\lambda$. The probability that no failure occurs during a time interval $\Delta t$ is $e^{-\lambda \Delta t}$. The failure rate is given by $\lambda = 1/\text{MTBF}$, where MTBF denotes the mean time between failures. When a malfunction occurs, the affected AGV stops and remains unavailable until the repair process is completed. The repair time is also modeled as an exponentially distributed random variable, with rate 1/MTTR, where MTTR denotes the mean time to repair. Table II summarizes the failure rates and corresponding MTBF and MTTR values considered for the different AGV subsystems [15].

TABLE II. AGV SYSTEM FAILURES

| AGV subsystem | Failure rate (failures/year) | MTBF (year) | MTTR (minutes) |
| --- | --- | --- | --- |
| AGV software control system | 6 | 0.167 | 30 |
| Attachments | 2 | 0.5 | 30 |
| Traction system (battery, the brake system and the steering system) | 1.7 | 0.588 | 60 |
| Drive unit | 1.5 | 0.667 | 40 |
| Laser navigation system | 0.875 | 1.143 | 60 |
| Safety System | 0.375 | 2.667 | 40 |

To incorporate AGV malfunctions into the digital model, a new Python script behavior, named *FailuresScript*, was developed, and a property named *Broken* was added to the AGV component. All the script behaviors implemented for the model are publicly available in [12]. The *FailuresScript* generates the AGV malfunctions and repair durations according to exponential distributions parameterized using the MTBF and MTTR values reported in Table II. The parameters required by these distributions are initialized through the *OnStart*() method. The *OnRun*() method determines the occurrence time and type of the next AGV malfunction, together with the corresponding repair duration. When the scheduled malfunction occurs, the *Broken* property is set to true, interrupting the AGV operation. Any ongoing transport task is suspended, and the AGV remains unavailable until the repair time has elapsed. The *Broken* property is then reset to false, allowing the AGV to resume its operation. Fig. 3.a illustrates the operation of the *OnRun*() method, where $T_{sim}$ denotes the current simulation time.

AGV movement and task execution are implemented through the *ResourceScript* behavior. Its *OnSimulationUpdate()* method updates the AGV position according to the assigned transport task and monitors the value of the *Broken* property. When *Broken* is set to true, AGV movement and task execution are immediately paused. Once the malfunction has been repaired and *Broken* is reset to false, the AGV resumes the interrupted task. Fig. 3.b summarizes the integration of the malfunction mechanism implemented in *FailuresScript* with the AGV operational logic implemented in *ResourceScript*.

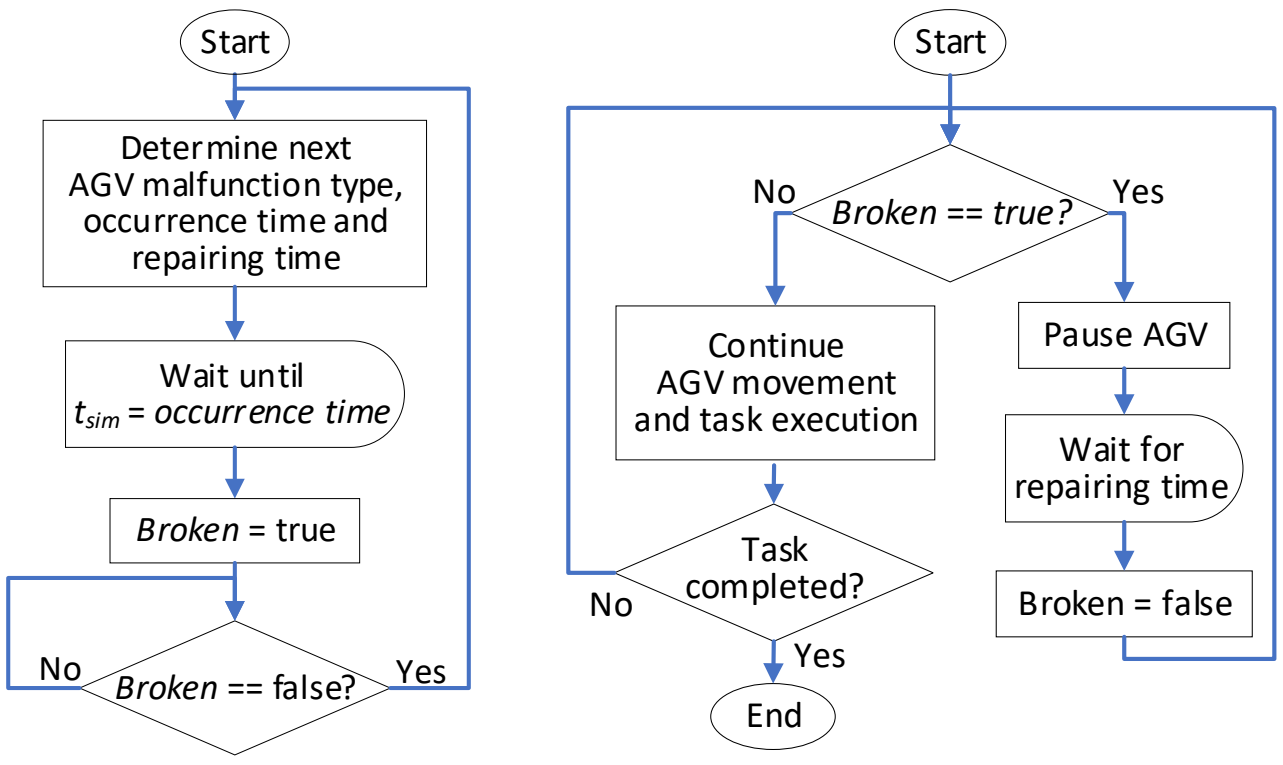

a) *OnRun*() method in the *FailureScript*.

b) *OnSimualtionUpdate*() method in the *ResourceScript*.

Fig. 3. Implementation of AGV malfunctions.

# 3. IIoT Data Exchange

The operation of the smart manufacturing plant relies on the continuous exchange of information among sensors, actuators, machines, robots, mobile assets, industrial controllers, and management and monitoring systems. This IIoT data exchange enables the coordination of material flows, production operations, quality inspection, warehouse management, and plant-wide monitoring. They include both event-driven messages, generated in response to actions in the manufacturing process, and periodic messages reporting the status and performance of industrial assets. This section describes the IIoT messages exchanged among the main components of the plant.

Fig. 4 illustrates the message exchange among the devices and nodes involved in the storage warehouse. For clarity, the figure only shows aperiodic, event-driven messages. Fig. 4 also illustrates physical transport operations of material. The messages and transport operations are identified using numerical labels that are referenced throughout the following description. The WMS and the AGV controller are software entities and are represented as separate computing nodes for illustrative purposes. In a real deployment, they could be hosted on either the same computing platform or different edge or central computing nodes. Each storage cell is equipped with a sensor that sends a *TransitMaterial* message to the WMS whenever the cell changes from occupied to empty or from empty to occupied (① in Fig. 4). Based on these events, the WMS maintains an up-to-date representation of the warehouse inventory. The WMS also receives *MaterialRequest* messages from the production lines when additional steel sheets are required (②). Upon receiving a request, the WMS sends a *ServeMaterialCommand* message to the crane, specifying the storage cell from which it must be retrieved (③). In addition to these event-driven exchanges, the crane periodically reports its operational status to the WMS through *CraneStatusReport* messages. The crane retrieves the selected steel sheets and places them onto the conveyor (④), which transports them to the AGV pickup area (⑤). When the material reaches the end of the conveyor, a sensor sends a *SensorState* message to the AGV controller (⑥). The controller selects an available AGV and assigns the transport task by sending it a *TransportCommand* message (⑦). The selected AGV collects the material (⑧), transports it to the requested production line (⑨), and reports the completion of the task to the AGV controller through a *TransportCompleted* message (⑩). AGVs also transmit periodic *AGVStatusReport* messages containing their current position and operational state.

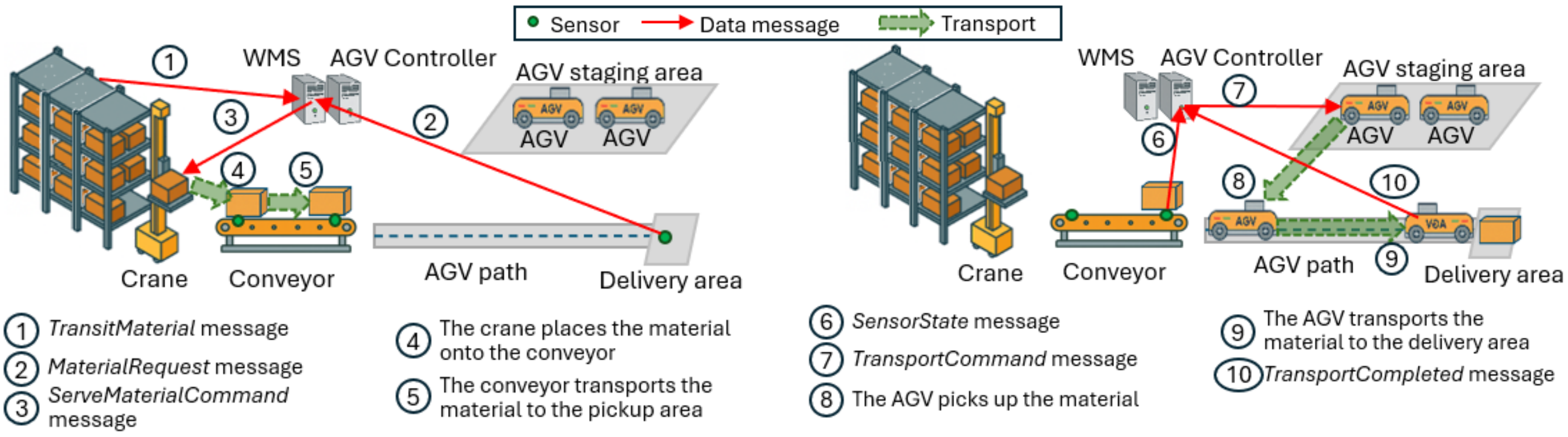

Fig. 4. Messages flow in the storage warehouse.

Fig. 5 illustrates the event-driven message exchanges and material transport operations within one of the three production lines. As in Fig. 4, the messages and physical transports are identified using numerical labels. The robot controllers are represented as separate computing nodes for clarity, although they may be deployed on the same or different computing platforms in an actual industrial system. A sensor installed in each delivery area detects when no steel sheets are available and periodically sends a *MaterialRequest* message to the WMS until new material is supplied (② in Fig. 4). When material is available in the delivery area, the corresponding sensor sends a *SensorState* message to the controller of the robotic arm responsible for feeding the production line (① in Fig. 5). The two robotic arms supplying the same press line periodically transmit *RobotState* messages to their controllers and exchange state information to coordinate their operation. A sensor at the entrance of the conveyor determines when a new steel sheet can be admitted and sends a *FeedRequest* message to both robotic arm controllers (②). Based on the sensor information and the state of the two robots, the appropriate controller sends a *FeedCommand* message to its robotic arm (③). The selected robot then places a steel sheet onto the conveyor (④), which transports it toward the first press (⑤).

When the steel sheet reaches the end of the conveyor, a sensor sends a *FeedPressRequest* message to the controller of the robotic arm responsible for loading the first press (⑥). Each press reports changes in its operational state to the controllers of the robotic arms involved in loading, unloading, or transferring material through *PressState* messages. These messages indicate, among other events, when a sheet must be loaded or unloaded and when a pressing operation starts or finishes (⑦, ⑩, ⑪, ⑭, ⑮, and ⑱). Based on the received press-state information, the robot controllers determine when the corresponding material-handling operations can be safely executed. For the second and third presses, the controllers consider the states of both the preceding and succeeding presses to coordinate the transfer of sheets between them. Once an operation is authorized, the appropriate controller sends a *FeedPressCommand* message to the corresponding robotic arm (⑧, ⑫, ⑯, and ⑳). The robotic arms then load the sheets into the presses or transfer them to the next manufacturing stage (⑨, ⑬, ⑰, and ㉑).

After the third pressing operation, a robotic arm places the processed sheet onto a conveyor (㉑) leading to the quality inspection area. The conveyor transports the sheet to the camera station (㉒), where a sensor generates a *SheetInQualityControlArea* message to notify the camera controller of its arrival (㉓). The camera controller then sends a *StartImageCapture* message containing the required image-acquisition parameters (㉔). The camera captures five images at intervals of 500 ms and transmits them to a nearby computing node through *CameraData* messages for real-time defect analysis (㉕). After analyzing the images, the computing node sends a *QualityResult* message indicating whether the sheet satisfies the quality requirements (㉖). If a defect is detected, the robot controller sends a *RemoveProduct* command to the robotic arm responsible for removing defective sheets (㉗a), and the robot removes the sheet from the production line (㉘a). Otherwise, the accepted sheet continues to the end of the conveyor (㉗b), where a sensor generates a *ProcessFinalized* message (㉘b). A human operator then collects the sheet and places it into a box (㉙b). Once the box is full, a sensor sends a *PickMaterialRequest* message to request its transport to the shipping warehouse (㉚b).

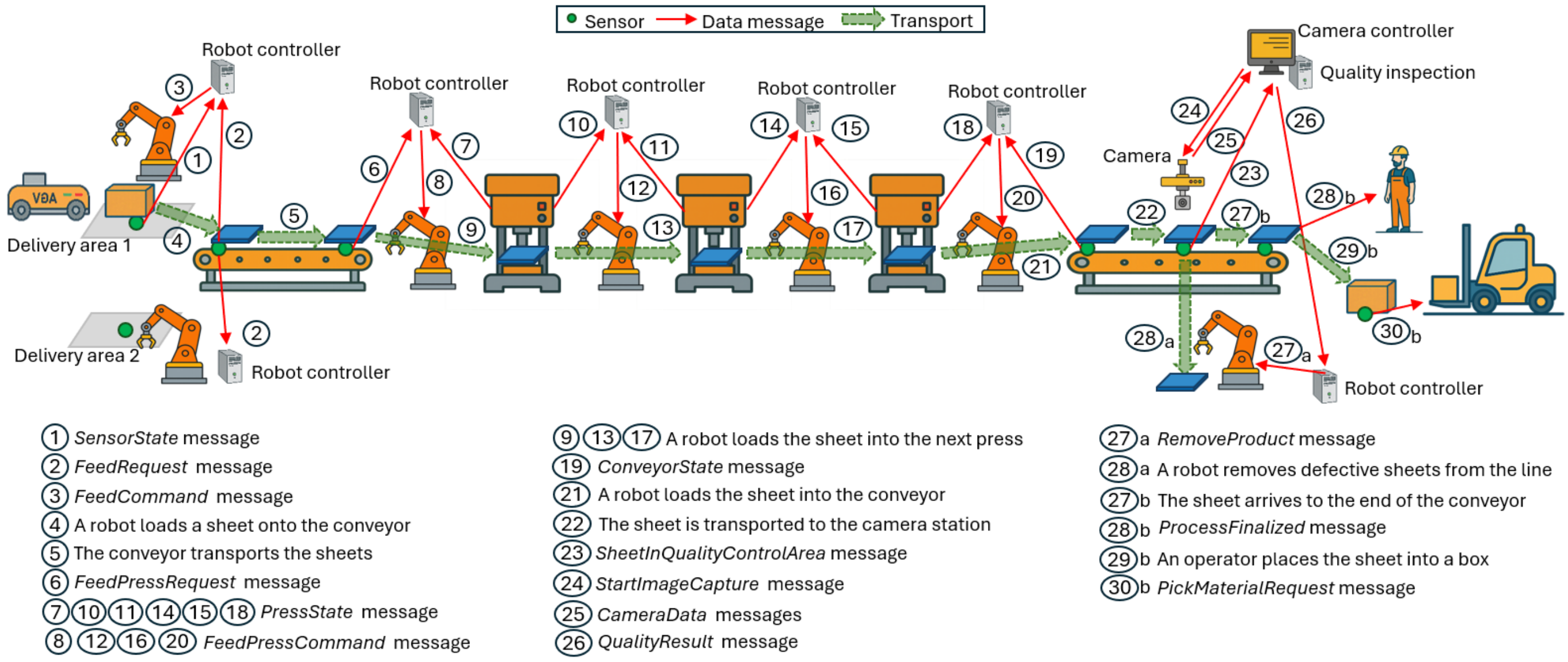

Fig. 5. Message flow in a production line.

When the forklift places a box at the entrance of the shipping warehouse conveyor, a presence sensor is triggered and activates the conveyor. After the box reaches the crane loading area, another sensor sends a *SensorState* message to the shipping WMS, indicating that a new box is ready for storage. The WMS sends a *PickMaterial* command to the crane, specifying the destination cell. The crane then transfers the box to the selected cell and periodically reports its operational state to the WMS through *CraneStatusReport* messages.

In addition to the messages used to coordinate manufacturing and material-handling operations, the CMS receives periodic status and performance reports from the main control and management components of the plant. These messages provide an aggregated view of plant operation and complement the event-driven messages exchanged during the production process. Each warehouse WMS sends *StorageStatistics* messages containing warehouse occupancy information and crane performance metrics, including the number of completed tasks and the time spent in different operational states. The AGV controller sends *TransportStatistics* messages reporting completed transport tasks, average AGV velocity, and the proportion of time that the AGVs spend in states such as busy, idle, broken, or under repair. Similarly, the robotic arm and press controllers send *RobotStatistics* and *PressStatistics* messages, respectively, reporting the number of processed sheets and the time spent in each operational state. Finally, the quality control system sends *QualityControlStatistics* messages containing the number of inspected sheets, the observed defect rate, and the operational status of the camera and its controller.

Each warehouse WMS sends *StorageStatistics* messages reporting occupancy levels and crane performance metrics, such as the number of executed tasks and time spent in different states. The AGV controller transmits *TransportStatistics* messages detailing completed transport tasks, average AGV speed, and the proportion of time spent in states such as busy, idle, under repair, or maintenance. Robotic arm and press controllers send *RobotStatistics* and *PressStatistics* messages, respectively, summarizing processed sheets and time spent in each operational state. Finally, the quality control system reports its performance through *QualityControlStatistics* messages, including the number of inspected sheets, defect rate, and the operational status of the camera and its controller.

# 4. IIoT Data Messages

3GPP TS 22.104 [16] describes the characteristics of the traffic generated by several use cases across different application areas, as well as their corresponding communication requirements; a similar analysis is conducted by 5G ACIA in [17]. The traffic generated by industrial use cases ranges from small-sized, periodically transmitted messages to aperiodic messages that, in some instances, may be of very large size. Additionally, certain types of data traffic require deterministic communications with extremely stringent latency and reliability constraints, whereas other types of traffic do not impose time-critical requirements and are classified as non-deterministic traffic.

The applications represented in the implemented smart manufacturing scenario primarily fall within the ‘Factory automation’, ‘Logistics and Warehousing’, and ‘Monitoring and Maintenance’ domains defined in [12]. More specifically, the messages generated in the scenario are mainly related to the following use cases:

- Process and asset monitoring: numerous industrial wireless sensors installed throughout the plant provide insights into process conditions, environmental parameters, asset health, and material inventory. This type of traffic is characterized by short data messages requiring latency below 100 ms and a reliability of 99.99%.
- Plant asset management: communications aimed at updating and adapting assets or components to changing operating conditions and technological advancements. This use case is also characterized by the exchange of small data messages with 99.99% reliability and a periodicity of several seconds.
- Control-to-Control communications: communication between industrial controllers that must exchange data to execute coordinated tasks. An example is individual machines in an assembly line that communicate to manage the handover of workpieces from one machine to another. This use case generates periodic messages of approximately 1 kB with a periodicity of less than 10 ms or 50 ms, depending on the application. The communication requires that each message be delivered before the next one is generated, with ultra-high reliability ranging from 99.9999% to 99.999999% [16].
- Mobile robots: the use of mobile robots, such as AGVs, is recognized as a key application that will play an increasingly important role in future industrial and intra-logistics environments. Mobile robots provide flexible support for industrial operations, including material handling and transportation, and are capable of operating autonomously by sensing and responding to their environment. Mobile robots (particularly considering Use Case 3 as defined in [16]) generate periodic traffic, with message sizes ranging between 40 and 250 bytes, requiring latency between 40 ms and 250 ms, and a reliability of 99.9999%.

The characteristics and communication requirements specified in 3GPP TS 22.104 [16] were used as a reference to configure the messages described in Section 3 and included in the released datasets. Table III reports, for each message, its purpose, source and destination, payload size, latency and reliability requirements, acknowledgment policy, and transmission period, when applicable.

TABLE III. COMMUNICATION CHARACTERISTICS OF INDUSTRIAL MESSAGES

| Message | Description | Origin | Destination | Size (bytes) | Latency (ms) | Reliability (%) | ACK | Period *(ms)* | Related Use Case in [16] |
|---|---|---|---|---|---|---|---|---|---|
| *TransitMaterial* | Sensor updates | Sensor in a storage cell | WMS | 64 | 100 | 99.99 | yes | - | Process and asset monitoring |
| *ServeMaterial Command* | Command to collect material from a storage cell | WMS | Crane | 1kB | 50 | 99.9999 | yes | - | Control-to-Control (UC2) |
| *SensorState* | Sensor updates | Sensor in the conveyor | AGV Controller/Robot controller | 40 | 50 | 99.9999 | yes | - | Control-to-Control (UC2) |
| *CraneStatusReport* | Periodic crane status report | Crane | WMS | 1kB | 50 | 99.9999 to 99.999999 | yes | 50 | Control-to-Control (UC2) |
| *MaterialRequest* | Material request by the production line | Sensor in the delivery area # | WMS | 1kB | 50 | 99.9999 | yes | - | Control-to-Control (UC2) |
| *TransportCommand* | Assignment of a transport task | AGV Controller | AGV | 1kB | 50 | 99.9999 | yes | - | Control-to-Control (UC2) |
| *AGVStatusReport* | Periodic AGV status report | AGV | AGV Controller | 250 | < period | 99.9999 | - | 100 | Mobile robot (UC3) |
| *TransportCompleted* | Report of a completed transport task | AGV | AGV Controller | 1kB | 50 | 99.9999 | yes | - | Control-to-Control (UC2) |
| *StorageStatistics* | Shelves Statistics | Crane Controller | CMS | 1 MB | 500 | 99.99 | yes | 60 s | Process and asset monitoring |
| *TransportStatistics* | AGVs Statistics | Crane Controller | CMS | 1 MB | 500 | 99.99 | yes | 60 s | Process and asset monitoring |
| *FeedRequest* | Indicates that a steel sheet can be loaded in the conveyor that transport the steel sheets to the first press in a line | Input line conveyor | Input line robot controller | 40 | 50 | 99.9999 | yes | - | Control-to-Control (UC2) |
| *FeedCommand* | Command to load a steel sheet onto the conveyor | Input line robot controller | Input line robotic arm | 40 | 50 | 99.9999 | yes | - | Control-to-Control (UC2) |
| *RobotState* | Periodic robotic arm status report | Input line robotic arm | Input line robot controller | 1kB | < period | 99.9999 | - | 50 | Control-to-Control (UC2) |
| *FeedPressRequest* | Conveyor Sensor Update | Input Line Conveyor | Feed press robot controller | 40 | 500 | 99.9999 | yes | - | Control-to-Control (UC2) |
| *PressState* | Press status report | Press | Feed press robot controller | 1kB | 50 | 99.9999 | yes | - | Control-to-Control (UC2) |
| *FeedPressCommand* | Command to load or transfer a steel sheet from one press to the following press or process | Robot controller | Robotic arm | 1kB | 50 | 99.9999 | yes | - | Control-to-Control (UC2) |
| *ConveyorState* | Conveyor Sensor Update | Output Line Conveyors | Feed Press Robot Controllers | 40 | 50 | 99.9999 | yes | - | Control-to-Control (UC2) |
| *SheetInQuality ControlArea* | A new processed steel sheet is in the quality control area | Sensor in quality control area | Camera controller | 40 | 50 | 99.9999 | yes | - | Control-to-Control (UC2) |
| *StartImageCapture* | Quality Camera Commands | Camera Controller | Camera | 1kB | 50 | 99.9999 | yes | - | Control-to-Control (UC2) |
| *CameraData* | Captured images in the quality control process | Camera | Computer in the quality control process | 7527.6 kB | 100 | 99.9 | yes | - | - |
| *QualityResult* | Indicates that the sheet does not meet the quality standards | Computer in the quality control process | Robotic arm Controller | 1kB | 50 | 99.9999 | yes | - | Control-to-Control (UC2) |
| *RemoveProduct* | Command to remove the faulty steel sheet from the line | Robotic arm Controller | Robotic arm | 1kB | 50 | 99.9999 | yes | - | Control-to-Control (UC2) |
| *ProcessFinalized* | Indicates that the processed steel sheet is at the end of the press line | Sensor at the end of the last conveyor in the press line | WMS of the shipping warehouse | 40 | 50 | 99.9999 | yes | - | Control-to-Control (UC2) |
| *RobotStatistics* | Robot statistics | Robot Controllers | CMS | 100kB | 500 | 99.99 | yes | 60s | Process and asset monitoring |
| *PressStatistics* | Press statistics | Presses | CMS | 100kB | 500 | 99.99 | yes | 60s | Process and asset monitoring |
| *QualityControl Statistics* | Quality control statistics | Camera Controller | CMS | 100kB | 500 | 99.99 | yes | 60s | Process and asset monitoring |
| *PickMaterialRequest* | Request to store a box with manufactured steel sheets | Sensor at the end of the conveyor in the shipping warehouse | WMS in the shipping warehouse | 40 | 50 | 99.9999 | yes | - | Control-to-Control (UC2) |
| *PickMaterial* | Command to pick and store a box with manufactured steel sheets | WMS in the shipping warehouse | Crane | 1kB | 50 | 99.999 | yes | - | Control-to-Control (UC2) |

# 5. Generation of IIoT Messages

VC 4.10 represents interactions among simulated components through mechanisms such as signals and process flows, as described in Section 2.2. In real smart manufacturing systems, these interactions commonly involve data messages exchanged among sensors, actuators, machines, robots, controllers, and management platforms over wired or wireless communication networks. However, VC 4.10 does not natively generate communication-level representations of these interactions or record the characteristics of the corresponding IIoT messages. Consequently, the original digital model could not produce a dataset describing the communication traffic associated with plant operation. To address this limitation, we have developed new behaviors that are integrated into the components of the simulated plant. These extensions emulate the generation of IIoT messages and record their principal traffic characteristics and communication requirements. The implemented behaviors are the *CommunicationModule*, *ComTriggerSignal*, and *ComInfoSignal*; a Python script behavior named *CommunicationModuleScript*; and a new component named *MessageLogger*. The developed behaviors, scripts, and component are openly available in [12]. The proposed implementation does not simulate message transmission over a specific industrial network or generate the complete application payload of each message. Instead, it produces message-level traffic traces containing the information required to characterize when messages are generated, which components exchange them, and their principal communication attributes. The following subsections describe how these extensions interact with the existing component behaviors to generate and record both periodic and aperiodic event-driven messages.

## 5.1 Periodic messages

*CommunicationModuleScript* defines the messages that the corresponding component can generate. For each message type, the script stores the parameters required to characterize the corresponding traffic. These parameters include a message identifier, the origin and destination of the data, generation time, message size, transmission period for periodic messages, latency and reliability requirements, and an indication of whether an acknowledgment (ACK) is required. The values of these parameters are configured using the industrial traffic models and use cases described in Section 4, which are primarily based on 3GPP TS 22.104 [16].

Fig. 6 illustrates the procedure in the *CommunicationModuleScript*, specifically within the *OnRun()* method, to generate a periodic message. In the figure, $t_{sim}$ denotes the current simulation time, $t_{ini}$ is the generation time of the first message, $t_{next}$ stores the scheduled generation time of the next message, and $p$ is the message period. Initially, $t_{next}$ is set to $t_{ini}$. When the simulation reaches the scheduled generation time, the *sendMsg()* method is invoked to generate a new instance of message $M$. The next generation time is then scheduled according to the configured period, and the procedure is repeated throughout the simulation. The *sendMsg()* method encapsulates the metadata associated with the generated message (the generation time, origin and destination, message size, periodicity, and latency and reliability requirements) into a signal called *CommunicationModule*. Any component connected to this signal can detect a change in its value and access the corresponding message metadata. This is the case for the *MessageLogger*, a new component developed to log all messages generated in the scenario to a file. This component will be described in more detail in Section 5.3.

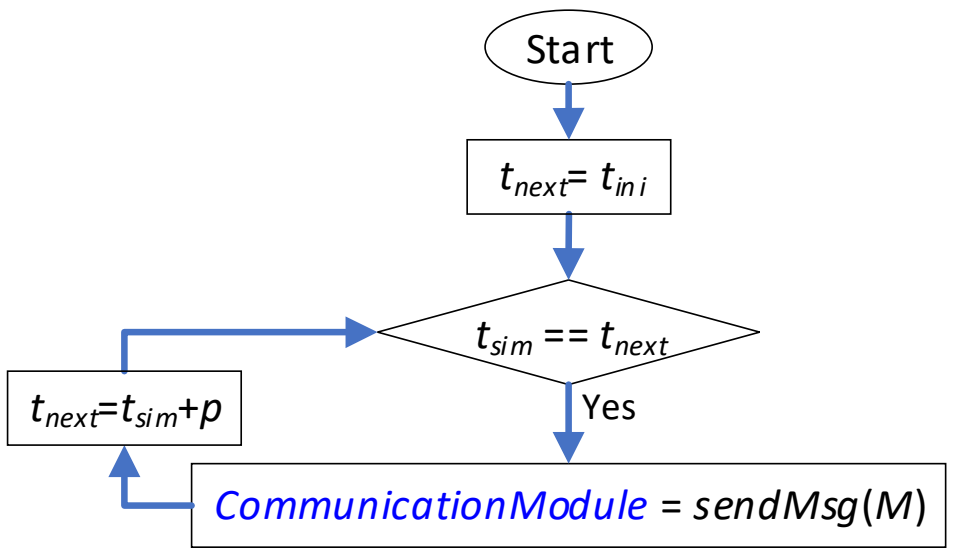

Fig. 6. Diagram flow of the generation of periodic IIoT messages in the *OnRun*() method of the *CommunicationModuleScript*.

## 5.2 Aperiodic messages

In industrial environments, many messages are generated in response to operational events rather than according to a predefined period. Such events may include a request received from another component, a change in the operational state of an asset, the activation or deactivation of a sensor, or a measurement exceeding a predefined threshold. These messages are therefore modeled as aperiodic event-driven messages. To implement their generation, the signal or logic corresponding to the triggering event must first be identified within the relevant component behavior. When the triggering event occurs, a new signal called *ComTriggerSignal* is updated with a value that identifies the event. The *CommunicationModuleScript* of the same or a different component that is connected to this *ComTriggerSignal* executes the *OnSignal*() method whenever *ComTriggerSignal* changes value. Fig. 7 illustrates the procedure implemented by the *OnSignal()* method. The method evaluates the value of *ComTriggerSignal* and maps the detected event $E_i$, where $i \in \{1, \ldots, n\}$, to its corresponding message $M_i$. The *sendMsg()* method is then invoked to generate the message and write its metadata to the *CommunicationModule* signal, from which it can be accessed by the connected *MessageLogger*.

Most message characteristics are statically configured in *CommunicationModuleScript*. However, some messages contain attributes whose values depend on the state of the simulation when the message is generated. For example, the AGV controller generates *TransportCommand* messages to assign transport tasks to different AGVs. Although all messages of this type share the same messasge size and communication requirements, their destination depends on the AGV selected for each task. In these cases, an additional signal named *ComInfoSignal* is defined. In the previous example, when a transport task is assigned, *ComInfoSignal* is updated with the identifier of the selected AGV. This value is passed to the *sendMsg()* method together with the message definition, as illustrated in Fig. 7, and is used to set the destination of the generated message. For each message type, *CommunicationModuleScript* identifies the message attribute represented by *ComInfoSignal* and incorporates its current value into the metadata written to the *CommunicationModule* signal.

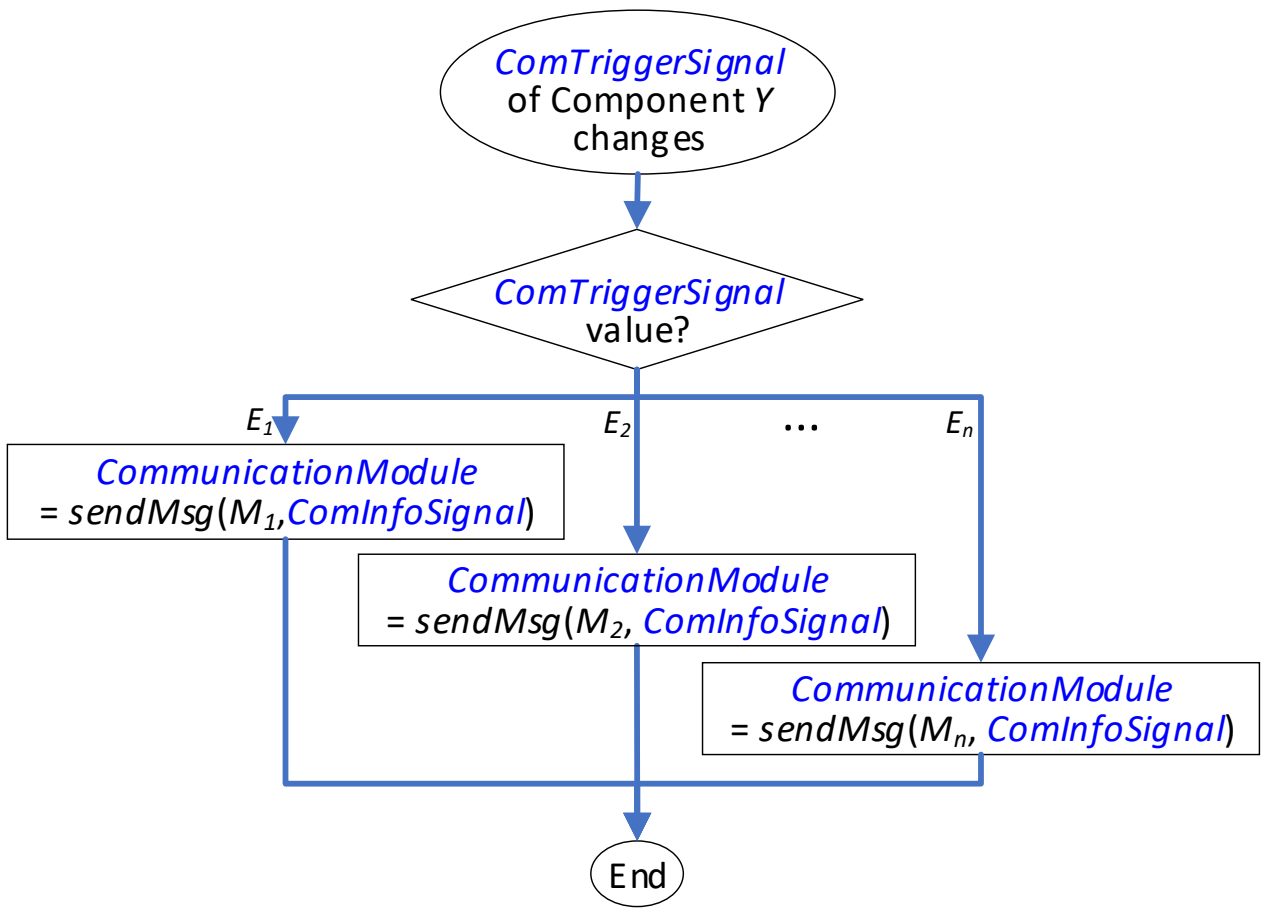

Fig. 7. Diagram flow of the generation of aperiodic messages in the *OnSignal*() method of the *CommunicationModuleScript*.

## 5.3 Logging of messages and operational context

A new component named *MessageLogger* was developed in VC 4.10 to collect the generated IIoT messages and produce the corresponding dataset files. The MessageLogger, which is openly released in [12], incorporates several script-based behaviors for collecting information message metadata, component positions, and operational states, and for writing this data into *csv* files. These behaviors are described next.

The *MessageLogger* includes a behaviour named *Get&ConnectCommunicationModules*, which establishes connections between the *CommunicationModule* signal of every component and the *CommCollector* behaviour within the *MessageLogger*. These connections are established at the beginning of the simulation by the *OnStart*() method of the *Get&ConnectCommunicationModules* behaviour. Once the connections have been established, the *OnSignal*() method of *CommCollector* is invoked whenever a component generates a new message and updates its *CommunicationModule* signal. The *MessageLogger* then reads the message metadata from the *CommunicationModule* signal of the originating component and uses the *exportDataCommunication()* method to append a new record to *data_communications.csv*. The structure and fields of this file are described in Section 6.

The *MessageLogger* also records the spatial evolution of the plant components through a script-based behavior named *PositionCollector*. At the beginning of the simulation, *MessageLogger* iterates over all components and records their initial positions and orientations in *data_positions.csv*. During the simulation, the *OnRun*() method of the *PositionCollector* behaviour periodically checks the current position and orientation of each component. When the displacement of a component relative to its most recently recorded position exceeds a predefined threshold, a new record containing its current position and orientation is appended to *data_positions.csv*. In the datasets released in [12], the check is performed every 0.5 s and the displacement threshold is set to 1 mm. The format of this file is specified in Section 6.

Additionally, the *MessageLogger* includes a script-based behaviour called *StateCollector*, which is responsible for monitoring and logging the operational state of each component throughout the scenario execution. Components whose operational state may change during the simulation incorporate a statistics behavior that dynamically updates a variable representing their current state. The *StateCollector* (within the *OnRun*() method) periodically monitors the value of this variable for all components and logs it in the *data_states.csv* file whenever a change is detected, as illustrated in Fig. 8. Fig. 8 summarizes how the *MessageLogger* accesses the communication, position, and state information associated with the plant components and writes it to the corresponding output files.

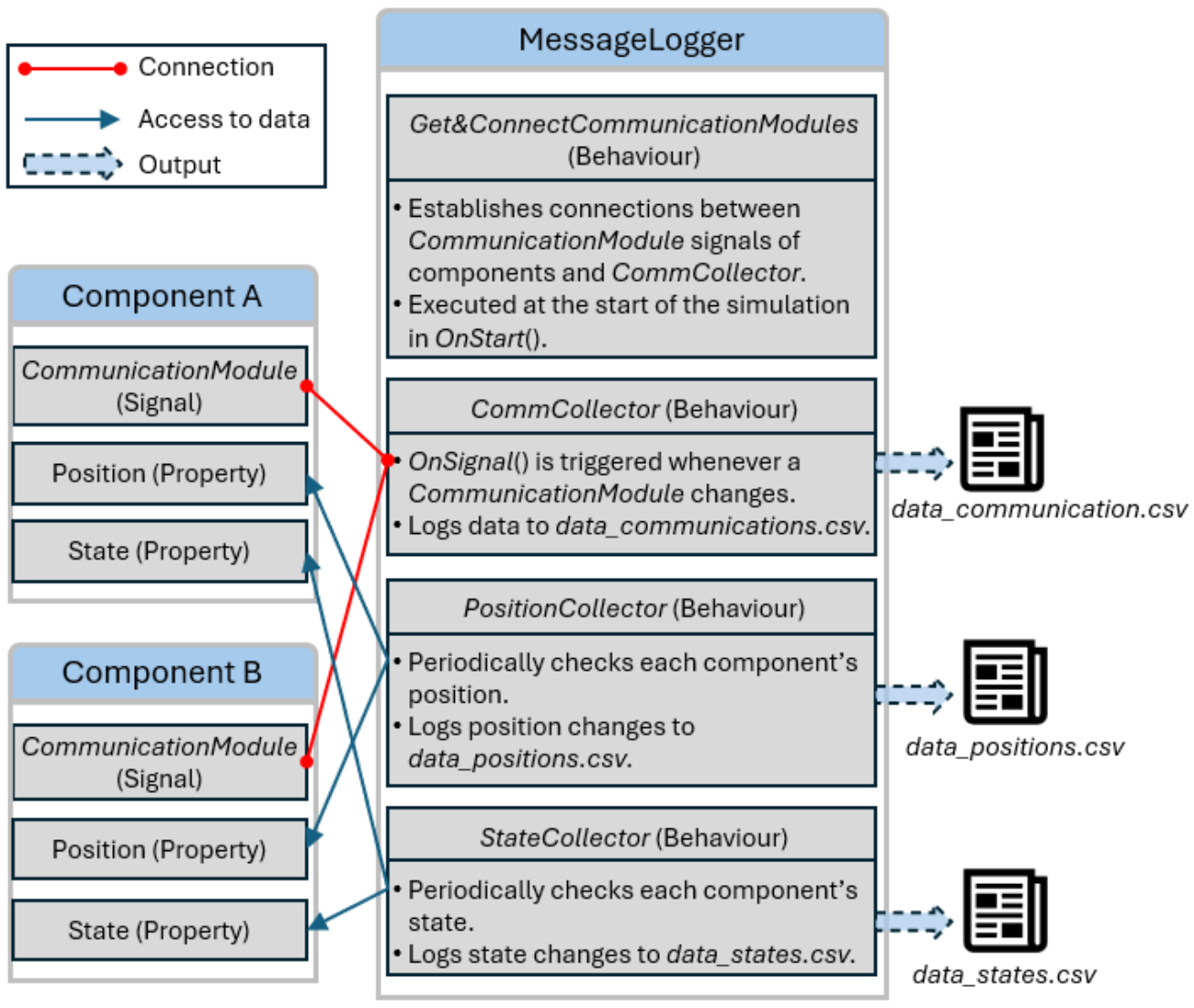

Fig. 8. Representation of the *MessageLogger*.

Additionally, each AGV independently logs any malfunction occurrence and subsequent repair in a separate file, following the format presented in Section 6. To achieve this, each AGV models malfunction events through its *FailureScript* behaviour (presented in Section 2.3). Whenever a malfunction occurs or is resolved, the *ResourceScript* behaviour detects the change and records the corresponding data in the *data_Failures_AGV#Y*.csv file, where "#*Y*" refers to the specific AGV.

# 6. IIoT Datasets

The digital model and the message-generation and logging extensions described in the previous sections were used to produce a collection of IIoT datasets representing complete smart manufacturing operations. This section describes the organization and content of the released datasets. The datasets are openly available in [12], together with the digital plant model and the extensions developed to generate and collect the IIoT message traces. The released datasets jointly capture the messages generated by the plant components and the spatial and operational context in which they are produced. They include scenarios representing normal plant operation and scenarios in which AGV malfunctions disrupt material transport and affect production activities and IIoT traffic generation.

Six datasets representing complete 24-hour production cycles are released, as summarized in Table IV. Datasets have been collected for scenarios with 2, 3, and 5 AGVs transporting materials between the storage warehouse and the production lines. Datasets have been produced under normal conditions where all AGVs, devices, and machines function adequately without interruption, and when AGV malfunctions may occur.

TABLE IV. Datasets Generated and Released [12]

| Dataset | Conditions | Number of AGVs |
| --- | --- | --- |
| Dataset_Normal_2AGVs | Normal | 2 |
| Dataset_Normal_3AGVs | Normal | 3 |
| Dataset_Normal_5AGVs | Normal | 5 |
| Dataset_Malfunctions_2AGVs | Malfunctions | 2 |
| Dataset_Malfunctions_3AGVs | Malfunctions | 3 |
| Dataset_Malfunctions_5AGVs | Malfunctions | 5 |

Each dataset contains several CSV files recording complementary information about the simulated manufacturing system. The three principal files are: 1) *data_communications.csv* which contains one record for every IIoT message generated during the simulation, 2) *data_positions.csv* which records the positions and orientations of the plant components, and 3) *data_states.csv* which records changes in their operational states. Additionally, a separate file *data_Failures_AGV#Y.csv* is produced for each AGV #*Y*, logging the moments when AGV malfunctions occur for each AGV and when the AGV is subsequently repaired.

All records include timestamps referenced to the beginning of the same simulation run. These timestamps enable the temporal alignment of the different files and make it possible to associate message-generation events with the positions and operational states of the corresponding industrial assets. Joint analysis of the files therefore provides a spatial, temporal, and operational view of IIoT traffic generation throughout the plant. It also supports the identification of relationships between manufacturing events, equipment behavior, asset mobility, and changes in communication traffic patterns.

The *data_communications.csv* file contains one record for each IIoT message generated during the execution of the scenario. Each record includes the following fields:

- *Iteration*: an integer that sequentially indexes each message in the order it was generated.
- *Timestamp*: the time (in ms) at which the message was generated, measured from the start of the scenario execution.
- *Origin and Destination*: the components that serve as the origin and destination of the message, respectively.
- *Message Type*: a string indicating the type of message generated.
- *Communication Type* and *Periodicity*: indicate whether the message is periodic (*p*) or aperiodic (*a*), and the periodicity of the messages (in ms) in case of periodic messages.
- *Data Size*: the amount of data transmitted in the message (in bytes).
- *Latency* and *Reliability*: the maximum latency (in ms) allowed for the message, and the required percentage of messages that must be delivered within this latency threshold.
- *ACK*: indicates whether an acknowledgement is required (*true* or *false*).

The *data_positions.csv* file contains information about the position and orientation of all components in the industrial plant throughout the scenario execution. At the beginning of the execution, the initial positions and orientations of every component are recorded. A new entry is added each time the position or orientation of a component changes by more than a predefined threshold (1 mm in the provided datasets [12]) during the scenario execution. Specifically, each record in the file includes the following fields:

- *Iteration*: an integer that sequentially indexes each entry in the file according to the order in which it was generated.
- *Name*: the name of the component.
- *Time*: the time (in ms) at which the position and orientation are recorded, relative to the start of the scenario execution.
- *Position_X, Position_Y* and *Position_Z*: the X, Y, and Z coordinates of the component within the scenario, measured relative to the center of the layout.
- *Orientation_X, Orientation_Y* and *Orientation_Z*: the angular orientation of the component, in degrees, with respect to the global reference axes of the scenario.

The *data_states.csv* file contains information about the operational state of the components. A component may transition between various states, such as *Blocked, Busy, BusyHandling, BusyWorking, Idle, InTransit, Moving, Picking, Placing, Transporting*, Broken, or Under Repair; we should note that the set of possible states may differ depending on the type of component. Monitoring these transitions provides valuable insights into the evolution of the scenario and the impact into the dynamics of data generation. At the beginning of the scenario execution, the initial state of all components is recorded. A new record is added each time a component transitions to a new state. Each entry in the file includes the following data:

- *TimeStamp*: the time (in ms) at which the component transitions to a new state, measured relative to the start of the scenario execution.
- *Component*: the name of the component.
- *State*: the new operational state of the component.

Finally, the file *data_Failures_AGV#Y.csv* contains information about malfunctions experienced by AGV #*Y* and repair times. Each entry in the file details:

- *TimeStamp*: the time in milliseconds (ms) when a malfunction occurs or the AGV is repaired, measured from the start of the scenario execution.
- *Component*: the name of the specific AGV.
- *Failure*: a numerical identifier indicating the type of malfunction that occurred (Table II).
- *Broken:* a boolean value where *true* signifies an AGV malfunction has taken place, and *false* indicates the AGV has been repaired.

# 7. Analysis and Characterization

IIoT message generation in smart manufacturing systems is closely related to the execution of production processes and the operational states and interactions of the industrial assets involved. The datasets released with this work jointly capture message-generation events and contextual information about the manufacturing system, including the spatial positions and operational states of the plant components. This information makes it possible to analyze not only the volume and temporal distribution of the generated traffic, but also the manufacturing activities and operational conditions responsible for it. The datasets can be analyzed at different levels of granularity: plant-wide, by area (storage warehouse, production area, shipping warehouse, and centralized monitoring system), by production line, or by groups of devices. This multilevel perspective facilitates the characterization of traffic patterns and their relationships with material flows, equipment utilization, production activity, and disruptive events.

This section analyzes the released datasets to demonstrate how the recorded communication, spatial, and operational information can provide insights into the behavior and dynamics of the smart manufacturing plant. The analysis first characterizes IIoT data generation under normal operating conditions and subsequently examines how an AGV malfunction affects manufacturing operations and the resulting communication traffic. For clarity, the analysis focuses on the datasets corresponding to the configuration with two AGVs transporting material from the storage warehouse to the three press lines.

## 7.1 Operation without malfunctions

Fig. 9 analyzes the IIoT messages generated within a single press line during the manufacturing of an individual steel sheet under normal operating conditions. The press-line configuration is illustrated in Fig. 9.a, whereas Fig. 9.b shows the size and generation time of the corresponding messages. The time reference (*time* = 0) corresponds to the moment when the line requests the loading of a new steel sheet, and robotic arms R1 or R2 place the sheet onto conveyor C1 at the beginning of the press line. As described in Section 2, each press line has two material-delivery areas, and R1 and R2 coordinate their operation to feed sheets into the line. The analyzed interval ends when the processed sheet reaches the quality inspection area and the camera completes the image-acquisition process. Fig. 9.b also indicates the instants at which robotic arms R1-R6 start and complete the operations required to transfer the sheet among conveyors C1 and C2 and Presses 1–3. These instants are identified from the transitions of the corresponding robotic arm controllers between the *BusyHandling* and *Idle* states recorded in *data_states.csv*. The transition from *Idle* to *BusyHandling* indicates the beginning of a material-handling operation, whereas the transition back to *Idle* indicates its completion. As the sheet advances through the production line, message-generation events coincide with the state transitions of the robotic arms and with the operations performed by the presses, conveyors, and sensors. Fig. 9.c identifies the production stage reached by the sheet at each relevant message-generation instant. The joint analysis of *data_communications.csv* and *data_states.csv* therefore makes it possible to temporally associate the IIoT messages with the manufacturing operations that trigger them. Furthermore, the analysis of the datasets shows that the message-generation sequence shown in Fig. 9.b is consistently repeated for the steel sheets processed, provided that no event interrupts or delays the production flow. This consistency demonstrates the deterministic behaviour of the system under stable operating conditions and underscores the strong correlation between production events and IIoT message-generation patterns.

During continuous operation, each press line processes several steel sheets simultaneously, with each sheet occupying a different stage of the manufacturing process. Consequently, the traffic generated by the line results from the temporal superposition of multiple instances of the message-generation pattern identified in Fig. 9, each associated with an individual sheet. Fig. 10.a shows the messages generated during the sequential introduction and simultaneous processing of multiple steel sheets. The figure also indicates the transitions of R1 or R2 to the *BusyHandling* state, corresponding to the introduction of a new sheet onto conveyor C1. When the production line operates at full capacity (i.e., the AGVs deliver sheets to the lines in a timely manner and there are no idle periods caused by material shortages), a new steel sheet is introduced every 13.2 s. This value corresponds to the interval between consecutive transitions of R1 or R2 to *BusyHandling*. Because the message-generation sequence associated with an individual sheet is repeated throughout

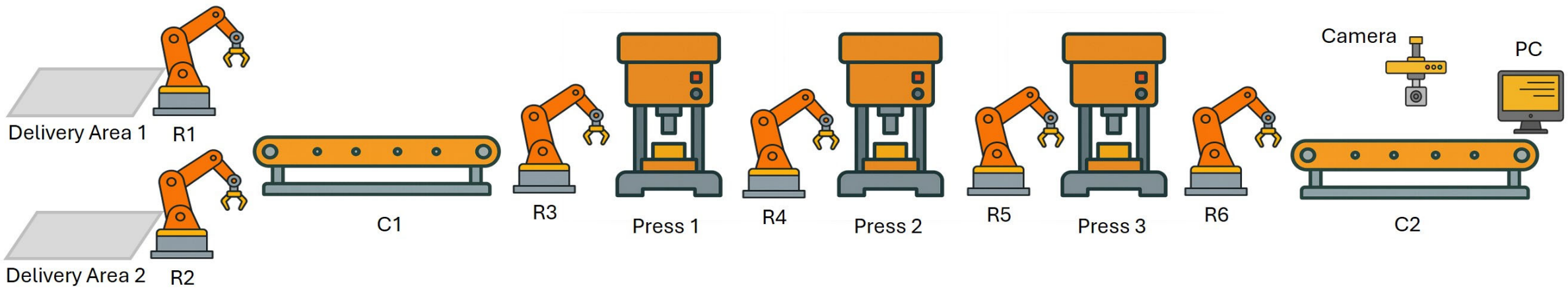

a) Representation of a press line.

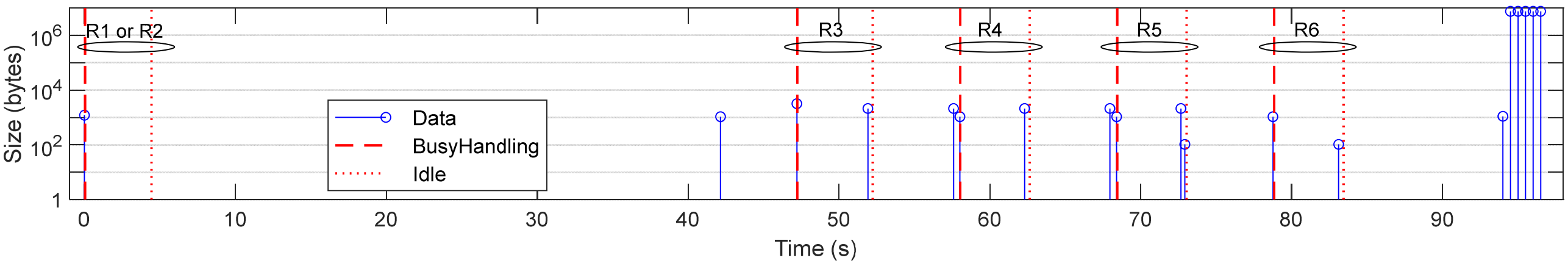

b) Data generated.

| | |
|---|---|
| *t*=0s: R1 or R2 loads a new sheet in conveyor C1. | *t*=68s: Press 2 has finished pressing work. Press 3 is empty. |
| *t*=42.2s: The sheet is at the end of conveyor C1. | *t*=68.4s: R5 moves the steel sheet from Press 2 to Press 3. |
| *t*=47.2s: Press 1 is empty. R3 loads the steel sheet in Press 1. | *t*=72.7s: Press 3 starts pressing work. |
| *t*=51.9s: Press 1 starts pressing work. | *t*=78.8s: R6 moves the steel sheet from Press 3 to conveyor C2. |
| *t*=57.6s: Press 1 has finished pressing work. Press 2 is empty. | *t*=83.1s: The steel sheet is in conveyor C2. |
| *t*=58s: R4 moves the steel sheet from Press 1 to Press 2. | *t*=94.0s: The steel sheet arrives at the quality control system. Quality inspection starts. |
| *t*=62.3s: Press 2 starts pressing work. | |

c) Production stages.

Fig. 9. IIoT messages produced in a press line during the manufacturing of a steel sheet without malfunctions.

production, the resulting traffic exhibits a regular temporal pattern. In particular, a processed sheet reaches the quality inspection system every 13.2 s, producing a group of large *CameraData* messages when the inspection camera captures and transfers the corresponding images. This behavior reflects the high degree of automation and synchronization of the production line, in which operations are executed according to a repeatable sequence with stable inter-operation intervals.

Occasional delays in material delivery by the AGVs can slightly alter this pattern. Fig. 10.b illustrates the data generated when such a delay occurs, along with the time instants when robotic arms R1 and R2 transition to the *BusyHandling* state. As shown, sheets are loaded onto the line every 13.2 seconds. Nevertheless, after a sheet is loaded at $t = 57$ s, the next one is not loaded until 45 seconds later. This delay is caused by a late material delivery from the AGVs, which subsequently propagates to the output of manufactured sheets at the end of the line. We can observe in Fig. 10.b that this delay slightly alters the data generation pattern. In particular, we can observe a change on the data peaks related to image acquisition at the quality control system. After a manufactured sheet arrives at $t = 152$ s, the next one reaches the quality control system 20.4 s later, instead of the usual 13.2 s. The delay at the output of the line is shorter than that at the loading stage because part of it is absorbed thanks to the sheets already loaded on conveyor C1 and waiting to be processed. When material delivery returns to normal, the regular pattern identified in Fig. 10.a is re-established.

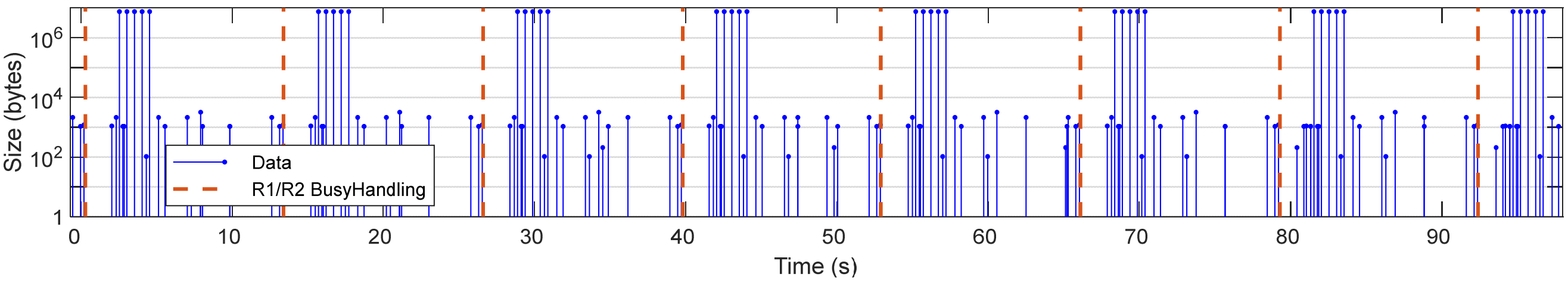

a) Steady-state operation of the press line.

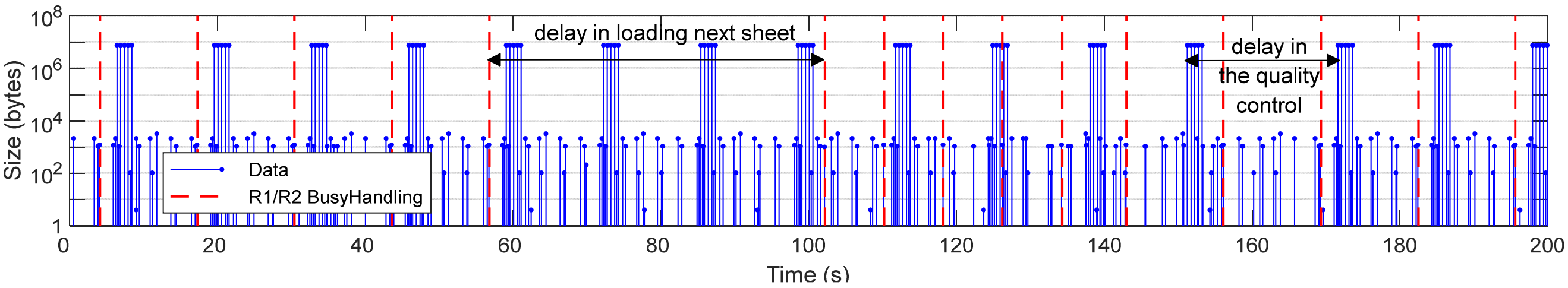

b) Operation affected by a delay in material delivery.

Fig. 10. Total size and generation time of the data produced in a single press line during the secuential manufacturing of steel sheets without malfunctions.

Fig. 11 presents the aggregate data-generation rate of the plant, considering both periodic and aperiodic messages generated by the three press lines, the storage and shipping warehouses, and the plant-wide monitoring system. The rate is calculated over consecutive 30 s intervals by dividing the total size of the messages generated within each interval by its duration. The figure also shows the average generation rate calculated over the complete 24-hour production cycle. Under the considered operating conditions, the plant generates data at an average rate of approximately 62 Mbps. Most of the generated messages have relatively small payloads but stringent latency and reliability requirements. By contrast, the largest data volumes are generated by the cameras used for automated quality inspection in the three press lines. Each raw image has a size of approximately 7 MB and a maximum delivery latency of 100 ms, corresponding to a transmission rate of 575 Mbps per image. If image transfers from cameras in different production lines overlap, the aggregate instantaneous throughput required by the quality inspection application may exceed 1 Gbps. These results illustrate the heterogeneity and burstiness of the IIoT traffic generated by the plant and the importance of considering both average and instantaneous data rates when dimensioning the underlying communication infrastructure.

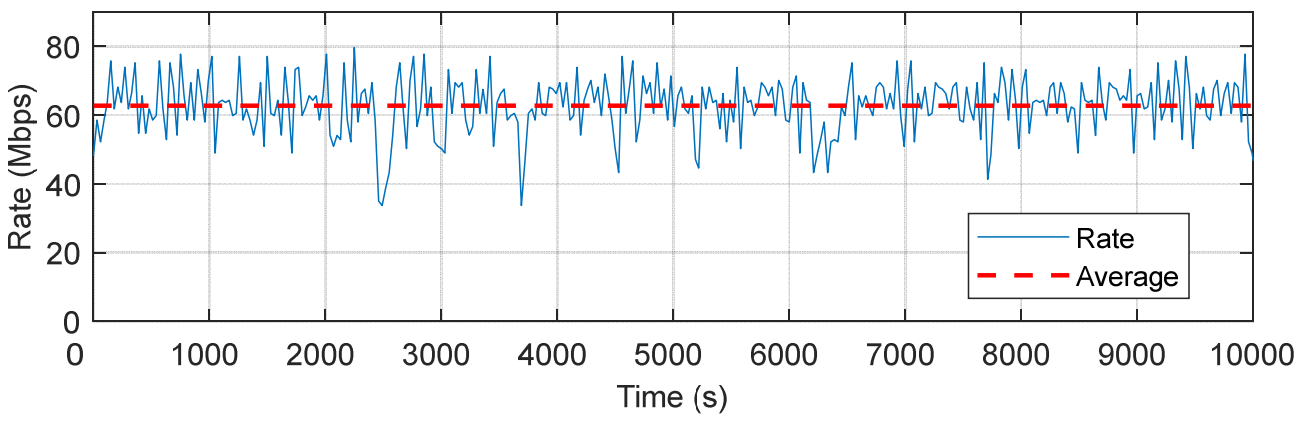

Fig. 11. Data generation rate (over 30 s intervals) in the plant when operating without malfunctions.

## 7.2 Operation with malfunctions

This section analyzes how an AGV malfunction affects manufacturing operations and IIoT message generation within the plant. Fig. 12 and Fig. 13 respectively show the AGV positions and the evolution of data size and generation time in the press lines during a malfunction affecting AGV2. Fig. 13 also shows the number of steel sheets available in the delivery areas of each press line and identifies the instants at which the AGV2 malfunction occurs and when it is repaired. Fig. 14 presents a top view of the storage and production areas and identifies the material pickup points in the storage warehouse, P1 and P2, and the delivery areas at the entrances of the production lines. D1 and D2 supply press line 1, D3 and D4 supply press line 2, and D5 and D6 supply press line 3. These labels are also used in Fig. 12 to identify the locations visited by the AGVs.

At the beginning of the interval shown in Fig. 12, both AGVs are continuously moving between the pickup and delivery areas of the production lines. At time 199 s, AGV2 experiences a malfunction and stops near delivery area D3. It remains stationary until its repair is completed at time 739 s. While AGV2 is unavailable, AGV1 continues supplying material to the three press lines. However, AGV1 alone cannot sustain the material-supply rate required for the continuous operation of all three lines. Consequently, the number of sheets available in some delivery areas progressively decreases and eventually reaches zero, as shown in Fig. 13. When a line has no sheet available for loading, its production flow is temporarily interrupted. During these interruptions, data generation in the affected press lines decreases significantly or even ceases, depending on the duration of the interval during which the line is not supplied with a new steel sheet for production, as reflected in Fig. 13.

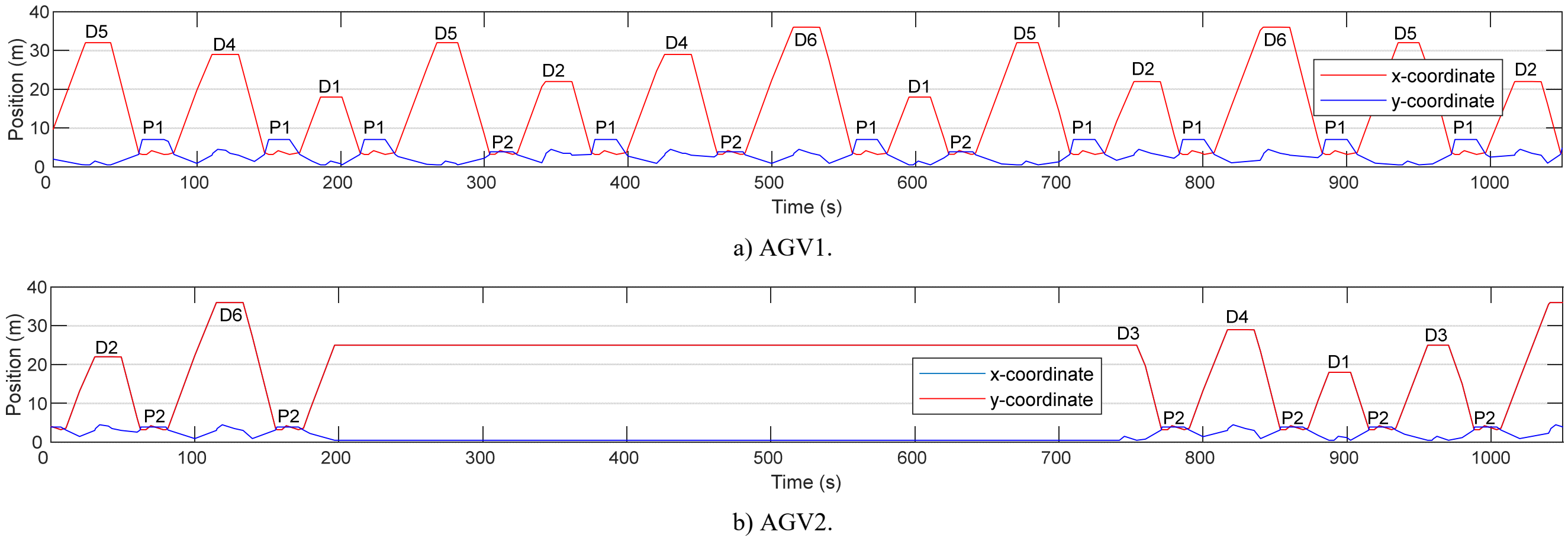

Fig. 12. Positions of AGVs over time during the occurrence of a malfunction affecting AGV2.

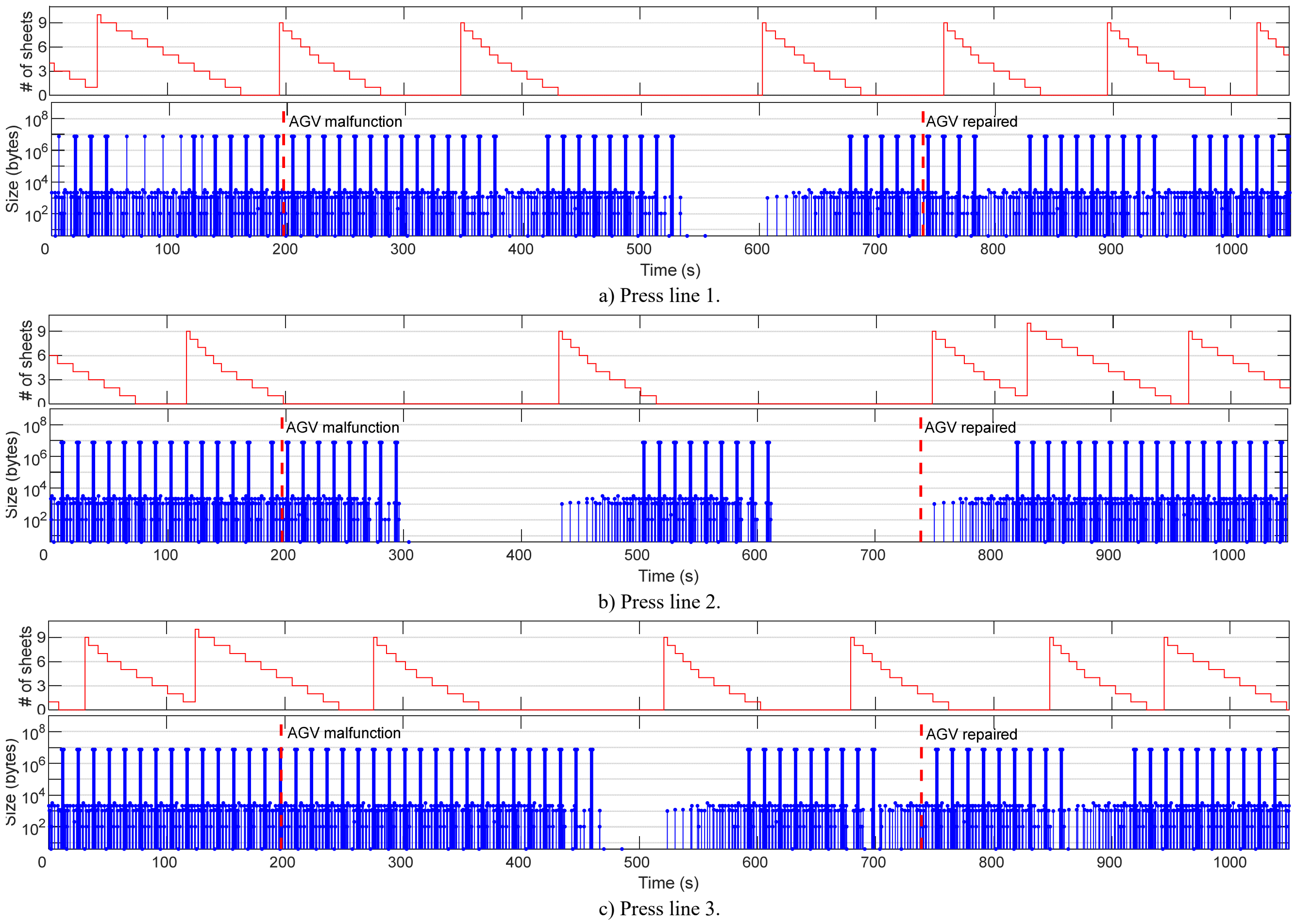

Fig. 13. Total size and generation time of the data produced in the press lines over time during the occurrence of a malfunction affecting AGV2. The figure also depicts the number of steel sheets in the delivery areas of each press line awaiting loading.

Inactive periods do not start immediately after the AGV malfunction but with a delay that varies across lines. This delay occurs because, at the time of the malfunction, each line still has a different number of sheets being processed or waiting in its delivery areas. These sheets temporarily buffer the effect of the AGV unavailability. Consequently, the delay between the AGV malfunction and the subsequent reduction in production activity and message generation differs among the lines. In the example shown in Fig. 12 and Fig. 13, AGV2 fails immediately before unloading material at delivery area D3 of press line 2. Consequently, this area remains blocked, and line 2 can only be supplied through delivery area D4. As a result, the material shortages in line 2 last longer than in lines 1 and 3, which continue to receive material through both of their delivery areas. After AGV2 is repaired, a recovery period can be observed before normal production resumes. The duration of this recovery period differs among lines, depending on how the transport tasks are reassigned to the AGVs. Over the malfunction period, the average data generation rate produced by the industrial processes decreases to approximately 38 Mbps. Once the recovery phase concludes, data generation in all lines returns to the regular pattern observed under normal conditions.

Overall, the example demonstrates how the datasets support causal analysis across multiple dimensions. The malfunction records identify the disruptive event, the position traces reveal the immobilization of the affected AGV, the operational and inventory information captures the resulting material shortages, and the communication traces show how these effects propagate to IIoT data generation.

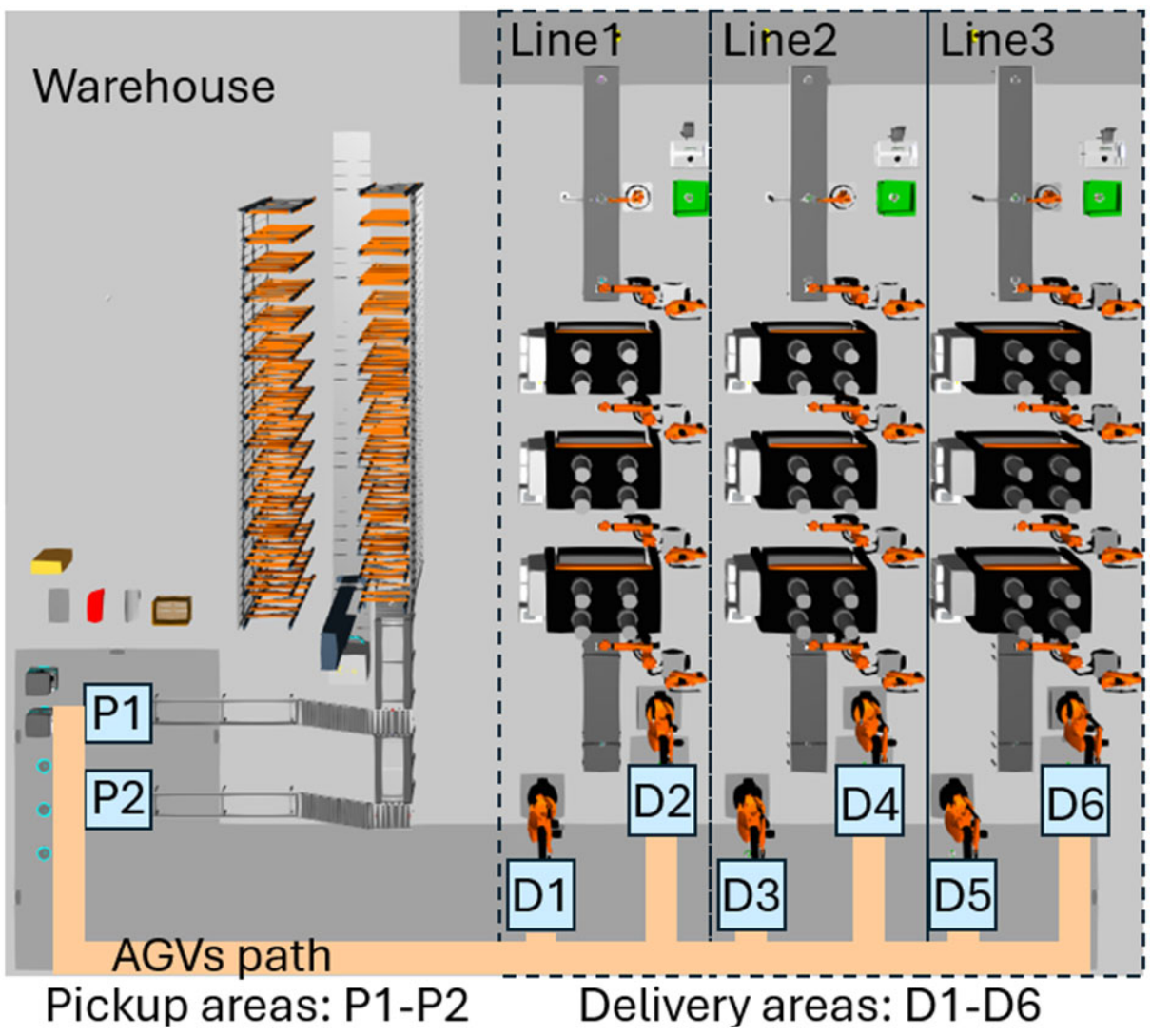

Fig. 14. Top-view layout of the production and warehouse zones of the plant (the shipping delivery area is not shown in the figure).

# 8. Modeling

The datasets released with this paper can be used as well to derive statistical models of the IIoT traffic by individual devices, groups of devices, or functional subsystems of the manufacturing plant under different operating conditions. It is also possible to analyze how the statistical distributions that characterize message-generation times are affected by particular events or malfunctions in the devices or processes within the plant. To illustrate this capability, this section models the time between messages associated with two representative traffic sources in the scenario: the occupancy sensors installed in the storage warehouse and the AGV controller (we consider the scenario where two AGVs transport material from the warehouse to the press lines). The models are derived separately for normal operating conditions and for periods during which one of the AGVs is unavailable because of a malfunction.

The sensors installed at each storage cell generate data (*TransitMaterial* messages) whenever a cell transitions from occupied to empty, or vice versa. Analysis of the dataset shows that the time elapsed between a cell becoming empty and being refilled (and thus between the corresponding messages) is constant and equal to 10 seconds, since material is replaced as soon as the cell is empty. However, the time between two consecutive messages generated when a cell transitions from occupied to empty is not constant, as it depends on the material requests received from the press lines. Fig. 15.a shows the probability distribution of the time between two consecutive messages (inter-message intervals) generated when a cell changes from occupied to empty while the plant operates without malfunctions. Based on the data presented in Fig. 15.a, the probability density function (PDF) of the time intervals between messages generated by the sensors in the storage cells of the storage warehouse can be modelled as[1]:

$$f_{stg,NC}(x) = \frac{1}{x \cdot \sqrt{2\pi}} \cdot \left[ \frac{p_1}{\sigma_1} \cdot \exp\left( \frac{-(\ln x - \mu_1)^2}{2\sigma_1^2} \right) + \frac{p_2}{\sigma_2} \cdot \exp\left( \frac{-(\ln x - \mu_2)^2}{2\sigma_2^2} \right) \right] \tag{1}$$

with $p_1=0.18$, $\mu_1=4.01$, $\sigma_1=0.13$, $p_2=0.82$, $\mu_2=3.63$, $\sigma_2=0.12$.

The PDF expressed in (1) is defined as the weighted sum, with weighting factors $p_1$ and $p_2$, of two lognormal distributions characterized by means $\mu_1$ and $\mu_2$, and covariances $\sigma_1$ and $\sigma_2$, respectively.

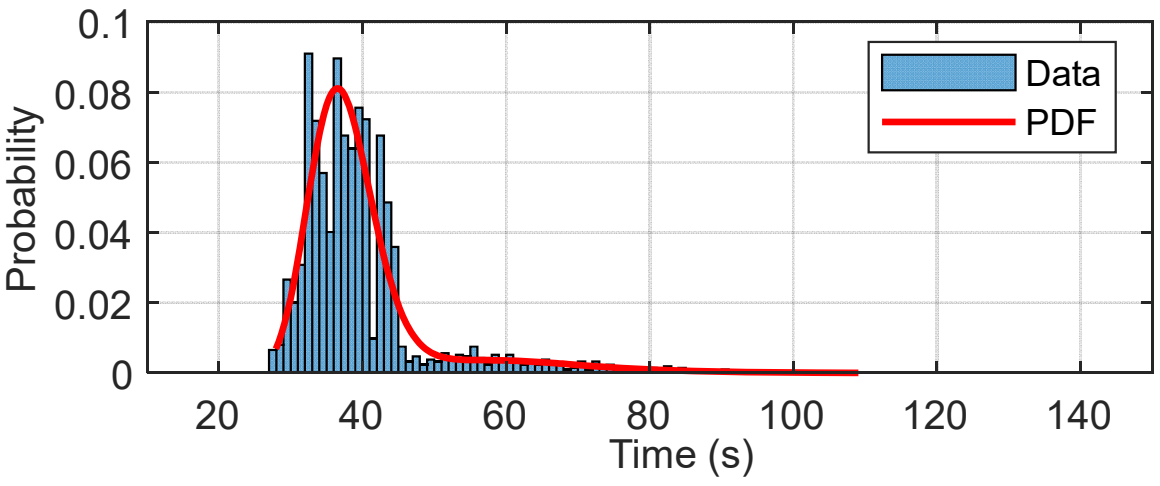

a) Without malfunctions.

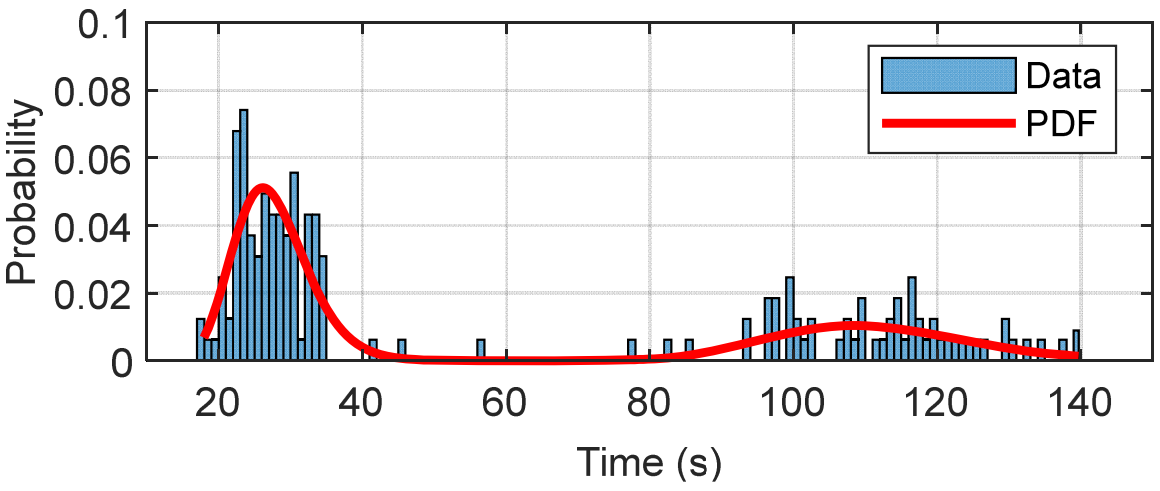

b) During AGV malfunctions.

Fig. 15. Probability distribution of the time between messages generated by the storage-cell sensors in the warehouse when a cell transitions from occupied to empty.

When production in the plant is affected by a malfunction in one of the AGVs that transport material from the storage warehouse to the press lines, the inter-message intervals generated by the storage-cell sensors change, as illustrated in Fig. 15.b. This figure shows the probability distribution of the time between two consecutive packets generated when a cell transitions from the occupied to the empty state during an AGV malfunction. When operating without malfunctions, most inter-message interval values are concentrated between 25 s and 45 s. However, during an AGV malfunction, the values are mainly distributed between 18 s–35 s and 92 s–140 s. Longer interval values is expected since an AGV malfunction reduces production activity in the press lines, thereby decreasing the demand for material from the storage warehouse. During AGV malfunctions, the time between consecutive packets generated by the storage-cell sensors (when transitioning from occupied to empty) can be modelled by the following PDF:

$$f_{stg,F}(x) = \frac{1}{x \cdot \sqrt{2\pi}} \cdot \left[ \frac{p_3}{\sigma_3} \cdot \exp\left( \frac{-(\ln x - \mu_3)^2}{2\sigma_3^2} \right) + \frac{p_4}{\sigma_4} \cdot \exp\left( \frac{-(\ln x - \mu_4)^2}{2\sigma_4^2} \right) \right] \tag{2}$$

with $p_3=0.36$, $\mu_3=4.70$, $\sigma_3=0.13$, $p_4=0.64$, $\mu_4=3.3$, $\sigma_4=0.19$.

Fig. 16 illustrates the probability distribution of the time intervals between messages generated by the AGV controller to assign material transport tasks to the AGVs (*TransportCommand* messages). In addition to these messages, the AGV controller periodically sends reports (*TransportStatistics* messages) every 60 s to the CMS and transmits acknowledgment (ACK) messages in response to those received from the AGVs and to material request messages from the press lines. When operating without malfunctions, Fig. 16.a shows that the time between consecutive *TransportCommand* messages is approximately uniformly distributed between 0 and 40 s. The probability of longer intervals decreases progressively, reaching negligible values around 80 s. The time between *TransportCommand* messages generated by the AGV controller can be modeled as a random variable whose PDF, denoted by $f_{ac,NC}(x)$, is defined as a weighted sum of a normal distribution and a lognormal distribution as:

[1] We evaluated the use of different distributions (Normal, Lognormal, Weibull, Gamma, and Exponential) and selected the one with lower AIC (Akaike Information Criterion) value. AIC is a statistical measure used to compare how well different models fit the same dataset (using Log-likelihood), while also penalizing models that use too many parameters (to avoid overfitting). We used a mixture model to better capture large values.

$$f_{ac,NC}(x)=\frac{p_5}{x\cdot\sigma_5\cdot\sqrt{2\pi}}\cdot\exp\left(\frac{-(\ln x-\mu_5)^2}{2\sigma_5^2}\right)+\frac{(1-p_5)}{\sigma\sqrt{2\pi}}\cdot\exp\left(\frac{-(x-\mu_6)^2}{2\sigma_6^2}\right) \tag{3}$$

with $p_5=0.6$, $\mu_5=27.6$, $\sigma_5=12.7$, $\mu_6=2.4$, $\sigma_6=0.99$.

When one of the AGVs fails and remains inoperative until repaired, the time between consecutive *TransportCommand* messages changes, as illustrated in Fig. 16.b. In this case, the probability of observing inter-message intervals between 30 and 40 s increases. This behaviour is expected since, during the malfunction, all transport tasks must be handled by the single operational AGV, which can only receive a new transport assignment after completing the current one. The PDF of the time between messages when an AGV malfunction can then be expressed as:

$$f_{ac,F}(x)=\frac{p_7}{x\cdot\sigma_7\cdot\sqrt{2\pi}}\cdot\exp\left(\frac{-(\ln x-\mu_7)^2}{2\sigma_7^2}\right)+\frac{p_8}{\sigma\sqrt{2\pi}}\cdot\exp\left(\frac{-(x-\mu_8)^2}{2\sigma_8^2}\right) \tag{4}$$

with $p_7=0.27$, $\mu_7=12.0$, $\sigma_7=7.0$, $p_8=0.73$, $\mu_8=3.64$, $\sigma_8=0.17$.

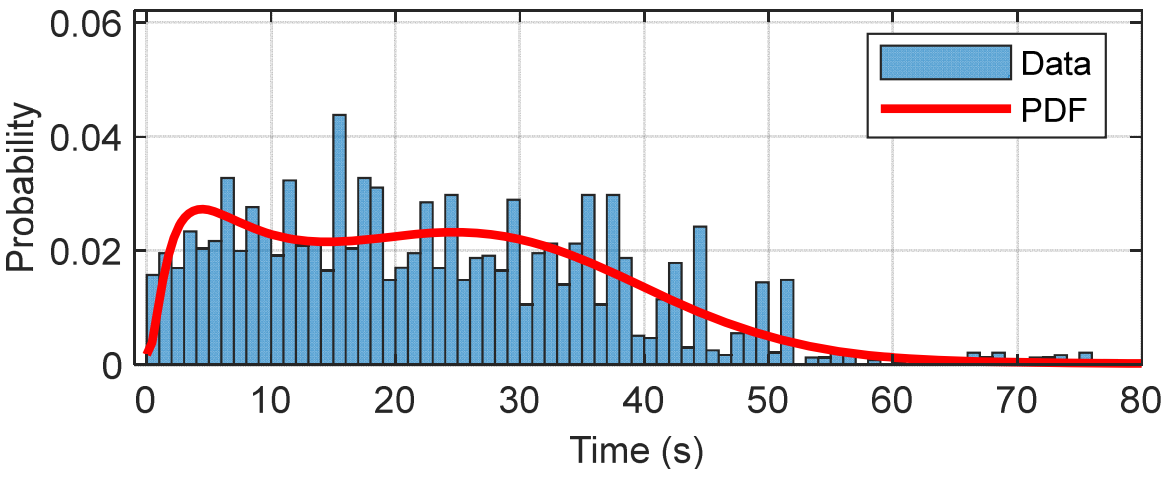

a) Without malfunctions.

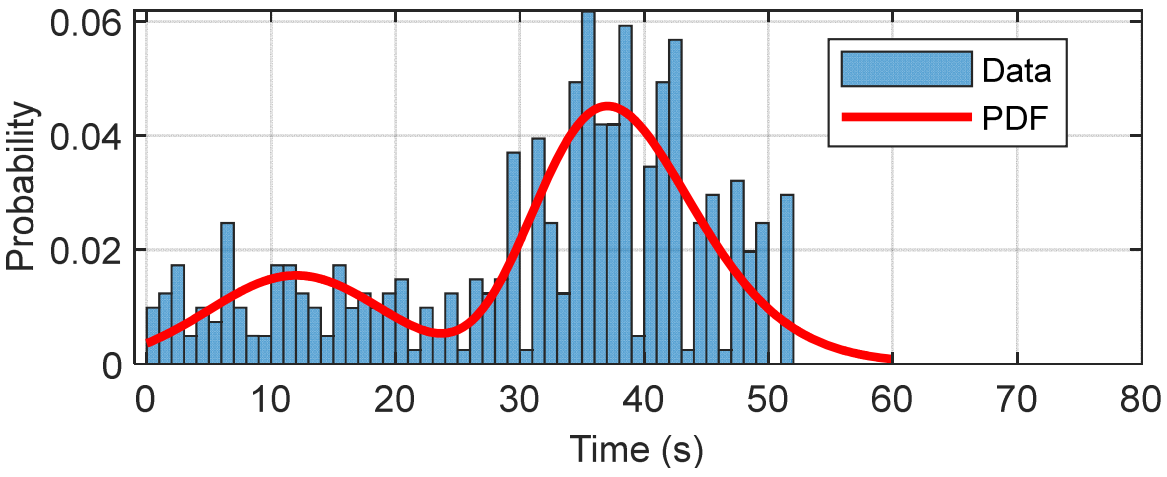

b) During AGV malfunctions.

Fig. 16. Probability distribution of the time between *TransportCommand* messages generated by the AGV controller to assign material transport tasks to the AGVs.

# 9. Discussion

Openly available industrial datasets that provide an integrated view of manufacturing operations and IIoT traffic remain scarce, primarily because of the confidentiality of industrial information and the complexity and cost of collecting data across complete production environments[2]. The datasets released with this work help address this limitation by providing detailed and time-aligned information about the operation of a simulated smart manufacturing plant. They jointly record the IIoT messages generated by industrial assets and control systems, their spatial positions, their operational states, and selected disruptive events. The datasets represent a valuable and unique resource for both academia and industry, as they enable a wide range of studies. Specific research use cases include industrial process monitoring and optimization, for which the position and operational-state records enable the analysis of production flows and bottlenecks. The malfunction traces, together with the logged message-generation records and system states records, can also support the development and evaluation of fault-detection and predictive-maintenance models for machinery such as AGVs or robotic arms. Moreover, the joint availability of message characteristics and the time-aligned positions of their sources and destinations can support the placement and dimensioning of edge-computing resources within the factory. Finally, the message-generation traces can support the design and evaluation of adaptive industrial network-management strategies. Taken together, these use cases make the datasets a reproducible benchmark for developing and comparing industrial process-monitoring, edge-computing, and network-management solutions under common operational conditions. These applications should be considered within the scope of the specific simulated manufacturing plant represented in the current datasets; generalization to other manufacturing processes or plant configurations may require additional validation. Although the disruptive events represented in the datasets are currently limited to AGV malfunctions, the openly released digital model facilitates the implementation of additional events and the generation of extended datasets. The openly released digital model and time-aligned datasets provide a reproducible basis for a digital-twin strategy that couples the manufacturing-process model with a digital network model, simulator, or experimental platform. The digital model can be used to generate what-if scenarios involving alternative plant configurations, operating conditions, and equipment failures, while the datasets provide the synchronized operational and communication information needed to evaluate their effects. In a physical deployment, data acquired through OPC UA or other industrial interfaces would be required to calibrate and synchronize the digital twin with the real manufacturing assets.

[2] For example, constructing an analogous dataset using OPC UA would require explicit data logging, time synchronization, and cross-system integration.

Building on the industrial network-management use case, the released datasets can also help design and test intelligent and autonomous industrial network management strategies. This is particularly interesting with the introduction of wireless networks such as 5G and the need for reconfigurable networks that can adapt their operation to the needs and dynamics of the industrial processes. As the datasets characterize message generation and communication requirements rather than transmission over a particular network, they can serve as traffic inputs to network simulation, emulation, or experimental platforms in which network-related effects and performance are evaluated. The datasets provide rich and realistic data that can support the training and evaluation of AI/ML-based and adaptive network management strategies to meet industrial communication requirements. AI/ML techniques can be used to predict how traffic patterns and demands evolve during production, or anticipate unexpected events that alter data generation patterns. Such predictions can be embedded into proactive network management strategies that adapt network configurations and resource usage to maintain deterministic service levels. These capabilities are essential for future 5G and beyond networks to support time-sensitive industrial services. The development of such AI/ML-based solutions critically depends on the availability of representative, high-quality industrial datasets, which remain scarce.

The datasets also enable the analysis of relationships between data messages and the operational states of industrial devices, helping to identify causal links between production events and the resulting data traffic patterns. For example, the analysis revealed that the data generated in a press line follows a recurring temporal pattern associated with the sequential manufacturing of steel sheets. When a sheet is loaded onto the line, a sequence of processes is triggered, each generating data messages that repeat for every processed sheet. Similarly, when an AGV malfunction occurs, the data generated by the press lines changes in a manner that depends on the number of sheets waiting for processing and on how the remaining AGV supplies the production lines. Recognizing these cause-and-effect relationships between production activities and data generation can help develop solutions (including AI/ML models) that learn how changes in one system component can influence others across the plant and predict the associated IIoT data patterns.

# 10. Conclusions

This paper presents a set of open IIoT datasets that provide fine-grained and time-aligned information about message generation in a smart manufacturing plant, together with the spatial positions and operational states of its machines, sensors, controllers, robotic systems, and mobile assets. The datasets capture heterogeneous and time-varying message-generation patterns, including periodic and event-driven aperiodic messages. By recording communication events and their spatial and operational context using a common simulation timeline, the datasets make it possible to investigate the relationships among manufacturing activities, equipment behavior, asset mobility, and IIoT traffic generation. The analysis of the datasets demonstrated how operational events, such as AGV malfunctions, lead to observable and quantifiable variations in traffic generation patterns. The paper also showed how the datasets can be used to generate stochastic models of IIoT data traffic.

The datasets have been generated by integrating communication traffic characteristics and requirements derived from representative industrial use cases specified by 3GPP and 5G-ACIA into a digital model of a manufacturing plant created with Visual Components. The model and scripts used to generate the message flows are openly released with the paper, together with six datasets covering 24-hour production cycles for scenarios with different numbers of AGVs in the plant, both with and without AGV malfunctions. These datasets represent a valuable resource for the community given the scarcity of publicly available IIoT datasets, and the relevance of such datasets for the data-driven management and optimization of smart manufacturing processes and networks. While the current release is limited to the modeled steel-sheet stamping plant and to AGV malfunctions, the openly released digital model provides a reproducible basis for generating extended datasets that incorporate additional plant configurations, equipment failures, and operating conditions.

# Acknowledgement

This work has been funded by the European Union’s Horizon Europe Research and Innovation Programme under the Zero-SWARM project (No. 101057083), and the MCIN/AEI/10.13039/501100011033 (PID2023-150308OB-I00) and “European Union NextGenerationEU/PRTR” (TED2021-130436B-I00), and the Generalitat Valenciana (CIAICO/2024/167).